\documentclass[aps,pre,reprint,superscriptaddress]{revtex4-2}
\usepackage{graphicx}
\usepackage[]{natbib}
\usepackage{color}
\usepackage{bbold}
\usepackage{tabu}

\usepackage{mathtools}
\usepackage{amsmath}
\usepackage{amssymb}

 \usepackage{hyperref}

\hypersetup{
	colorlinks=true,
	linkcolor=blue,
	citecolor=blue,
	urlcolor=blue
}

\newcommand{\Ra}{\langle R \rangle}
\newcommand{\Rb}{\langle R^2 \rangle}
\newcommand{\Rc}{\langle R^3 \rangle}

\newcommand{\ps}[1]{\langle \hat{\psi}(#1) \rangle}

\begin{document}

\title{Diffusion in systems with quenched random rates: exponential-like tails and log-normal fluctuations
}

\author{Lucianno Defaveri}
\affiliation{Racah Institute of Physics, Hebrew University of Jerusalem, Jerusalem 91904, Israel}
\affiliation{Department of Physics, Institute of Nanotechnology and Advanced Materials, Bar-Ilan University, Ramat-Gan 52900, Israel}
\author{Eli Barkai}
\affiliation{Department of Physics, Institute of Nanotechnology and Advanced Materials, Bar-Ilan University, Ramat-Gan 52900, Israel}

\begin{abstract}

Across experiments and simulations, particle spreading in a wide range of disordered systems often exhibits exponential statistics reminiscent of Laplace’s first law of errors. We investigate the microscopic origin of this behavior for diffusion in systems with quenched random rates, using thermal and athermal trap models, and uncover two distinct forms of universality. The disorder-averaged propagator exhibits universal large-distance statistics governed by the hopping rates and their moments. At the same time, the sample-to-sample fluctuations become log-normal. For thermal models we find a direct relation between fluctuations of $\ln P(x,t)$ and those of the underlying energy landscape, linking fluctuations of the spreading packet to fluctuations of the disordered medium. Athermal models have no energies, and the logarithm of the rates plays the role of the energy. A path expansion further reveals that backtracking trajectories generate correlations between the spreading dynamics and the quenched environment, producing slowly decaying corrections that remain significant over broad spatial ranges. Together, these results connect the mean and fluctuations of the propagator to distinct statistical properties of the disordered landscape and show why Laplace-like statistics arise broadly, irrespective of whether the long-time dynamics is normal or anomalous and of whether the rates are of thermal origin.

\end{abstract}

\maketitle

\section{Introduction}

Brownian motion, a Gaussian stochastic process, is widely observed across many disciplines. 
However, the emergence of exponential tails in the spreading packet of particles, frequently observed in laboratory experiments and numerical simulations, has challenged the traditional paradigm of diffusion \cite{Weeks2000,Chaudhuri2007,Hapca2009,Wang2009,Toyota2011,Stuhrmann2012,Wang2012,Guan2014,Kwon2014,Stylianidou2014,Soares2014,Lampo2017,Chakraborty2020,Xue2020,Metzler2020,HidalgoSoria2020,Miotto2021,Pastore2021,Rusciano2022,Pastore2022,Hu2023,Schramma2023,Yang2024,Burov2024,Joung_2025}. 
Such exponential tails arise for tracers diffusing inside cells, on disordered surfaces, and in glassy environments. 
In many, though not all, of these systems the disorder is relatively weak, so that diffusion remains normal, with the mean-square displacement scaling as $\langle x^2\rangle \propto t$ at long times \cite{Wang2009,Wang2012}, in some cases after a crossover from short-time subdiffusion \cite{Pastore2021,Rusciano2022}. 
Several stochastic models have been proposed to explain this behavior, including diffusing-diffusivity models \cite{Chubynsky2014,Jain2017}, Brownian yet non-Gaussian diffusion \cite{Wang2009,Chechkin2017,Postnikov2020}, and fractional Laplace motion \cite{Meerschaert2004,WeiWang2024}. 
These findings have important implications, for example for the rate of chemical reactions in heterogeneous environments \cite{Lano2018,Grebenkov2021,Sposini2024,Uchida2026}. For a recent review see \cite{Akimoto_2026}.

Chaudhuri, Berthier, and Kob \cite{Chaudhuri2007}, motivated by studies of tracers in disordered glassy environments, emphasized the role of trapping in this phenomenon. 
A tracked tracer in such systems typically follows a random trajectory, hopping between randomly spaced cages or traps. 
In the long-time limit, these trajectories, when analyzed through the mean-square displacement, exhibit either normal diffusion for weak disorder or anomalous diffusion otherwise. 
However, the long-time limit is not the main focus of many recent laboratory experiments. 
Instead, attention has shifted to the large-displacement regime at finite measurement times. 
In this regime, an exponential-like decay in the spreading packet of particles can emerge as a universal feature.

Following \cite{Chaudhuri2007}, several previous works studied this scenario using the continuous-time random walk (CTRW), demonstrating that exponential tails in the spreading packet of particles emerge quite generally under mild conditions, for example when the jump-length distribution is not fat tailed
\cite{Barkai2020,Wang2020,Pozo2021,Hamdi2024,Hamdi2026,Burov2024b}.
However, this class of models ignores a common feature of many experiments, namely quenched disorder and a fixed energy landscape that remains unchanged during the time of the experiment. 
A natural question is therefore whether, and under what conditions, exponential-like decay of the spreading packet arises in random-walk models with spatially quenched disorder \cite{Luo2018,Sokolov2021}. 
Despite its broad relevance, the precise mechanisms and criteria underlying this phenomenon in spatially quenched systems remain unresolved.

In an accompanying Letter  \cite{Letter26} we announced that exponential-like tails naturally emerge from the dynamics of a random walker in the one-dimensional quenched trap model. 
Remarkably, this behavior was found to be universal in the sense that it does not depend on the specific type of disorder. 
Whether the system ultimately exhibits normal or anomalous diffusion is largely irrelevant, since the phenomenon arises in a different regime altogether: the large-displacement limit at fixed observation time. 
In this regime, new physical behavior emerges, raising questions that lie beyond the traditional long-time analysis of diffusion.

In this manuscript, we present an extensive study of this phenomenon using the quenched trap model. Our goal is to highlight several key aspects, general questions, and a working principle that are likely to extend beyond this specific model. In particular, we show that Laplace-like behavior is found both for thermal models, in which the rates are set by an energy landscape and the temperature, and for athermal models \cite{woillez2020,Patel2026}, in which the rates are drawn directly from a distribution. We analyze the spreading density in two settings: for a fixed realization of the disorder and after averaging over disorder realizations. In principle, both descriptions are relevant to experimental protocols. In most previously studied models, this distinction does not arise because the environment is either explicitly assumed, or effectively treated, as rapidly fluctuating. A basic question is therefore whether the exponential-like tails emerge only after averaging the spreading packet over disorder realizations, or whether they are already intrinsic to a single realization of the disorder. To address this question, we study the sample-to-sample fluctuations of the spreading packet.

To analyze the large-displacement limit, we introduce the direct-path principle. To leading order, this approximation considers paths that move predominantly in one direction, effectively neglecting backtracking. This approach is simple and transparent and naturally leads to the universality of the exponential-like tails. However, unless the observation time is short, backtracking cannot be ignored. We therefore develop a framework that also accounts for such paths. Although this complicates the analysis, it reveals the important role of correlations between the random-walk dynamics and the underlying disorder. Including backtracking is also essential for meaningful comparisons between finite-time numerical simulations and theory. Remarkably, the resulting approach works well both with and without disorder averaging.

For thermal models, defined below, and without disorder averaging, the spreading packet depends on the specific realization of the energy landscape in which the random walk takes place. At finite observation times, this landscape can strongly shape the packet. A classical question in disordered systems is whether the system becomes self-averaging at long times, so that the spreading packet becomes reproducible and independent of the particular disorder realization. Here, however, the observation time is not necessarily large. This raises a different question: does self-averaging emerge in the large-displacement limit at fixed time? For small displacements and finite times, numerical spreading packets remain visibly realization-dependent, as shown below. We therefore investigate the sample-to-sample statistics of the large-displacement tails. We find that these fluctuations exhibit universal statistics related to the log-normal distribution. For thermal trap models, the fluctuations of the spreading packet across disorder realizations can be traced to fluctuations of the underlying random energy landscape. This connection highlights the important role of the density of states of the trap depths. Our results, however, are not restricted to systems obeying thermal detailed balance and apply more generally to models with random transition rates, which have no energies and in which the logarithm of the rates takes their place.

This paper is organized as follows. After introducing the model in Sec.~\ref{SecModel}, we present the direct-path approach in Sec.~\ref{SecMain}, which provides basic insight into the problem. In Sec.~\ref{SecOrder}, we analyze ordered systems, clarifying the physical meaning of the direct-path method. Some of our calculations are presented in Sec.~\ref{SecNOT}, while the backtracking-trajectory method is developed in Sec.~\ref{SecBack}. In Sec.~\ref{SecGamma} the theory is tested on an athermal model with Gamma-distributed rates, which shows that the main results do not depend on the thermal origin of the rates. Sample-to-sample fluctuations are studied in Sec.~\ref{SecFix}, followed by a comparison with a mean-field CTRW theory in Sec.~\ref{SecCTRW}. We conclude with a summary.

\section{Trap model, density of states, and observables} 
\label{SecModel}

We consider a random walk in a random environment on a one-dimensional lattice with unit lattice spacing, a class of models widely studied in physics \cite{Alexander1981,Machta1985,Derrida1983,DerridaPomeau1982,Monthus1996,LeDoussal1999,Burov2012,Kalaj2026} and mathematics \cite{Fontes2002,BenArous2005}.
The probability of finding the particle at position $x$ at time $t$ is $P(x,t)$, where initially
the particle is at the origin, $x=0$.
The evolution of the system is governed by a master equation with gain and loss terms between nearest neighbors:
\begin{equation}
\frac{ \partial P(x,t) }{ \partial t} = - R_x P(x,t) + \frac{ R_{x+1} }{2} P(x+1, t) + \frac{R_{x-1}}{2} P(x-1,t) .
\label{eq01}
\end{equation}
The transition rates $R_x> 0$ are time-independent, mutually independent, 
identically distributed random variables drawn from a common
probability density function (PDF) $f(R)$. 
This model describes a particle moving on a one-dimensional lattice,
 where residence times at each site are exponentially distributed with a rate $R_x$.
The dynamics are unbiased, with the particle hopping to $x\pm 1$ with equal probability $1/2$ after waiting at $x$. Clearly $P(x,t)$ depends on
the specific realization of disorder, namely on the set of rates $\{ R_x \}$.

 The first observable we consider is $\langle P(x,t) \rangle$, which is $P(x,t)$ averaged over the disorder.
It is formally
\begin{equation}
\langle P(x,t) \rangle = \int_{0} ^\infty ... \int_{0}
 ^\infty   \prod_{y=-\infty} ^{\infty}  f(R_y) d R_y P(x, t),
 \end{equation}
 where we used the assumption that the rates are statistically independent
 and identically distributed. 
 The averaging mimics a set of experiments all conducted in specific, mutually independent environments,
 which is a common situation in single particle tracking protocols. At large $|x|$ this requires a large number of environments, as discussed in Sec.~\ref{SecFix}.
 The second observable, treated in the second part of the manuscript, is the raw  $P(x,t)$. It refers to the outcome of packet spreading for a single realization. This exhibits correlations with the specific disorder configuration under study. While $\langle P(x,t)\rangle = \langle P(-x,t)\rangle$ from symmetry, $P(x,t)$ breaks reflection symmetry and may
 appear random.

\begin{figure}[b]
    \centering
    \includegraphics[width=0.85\linewidth]{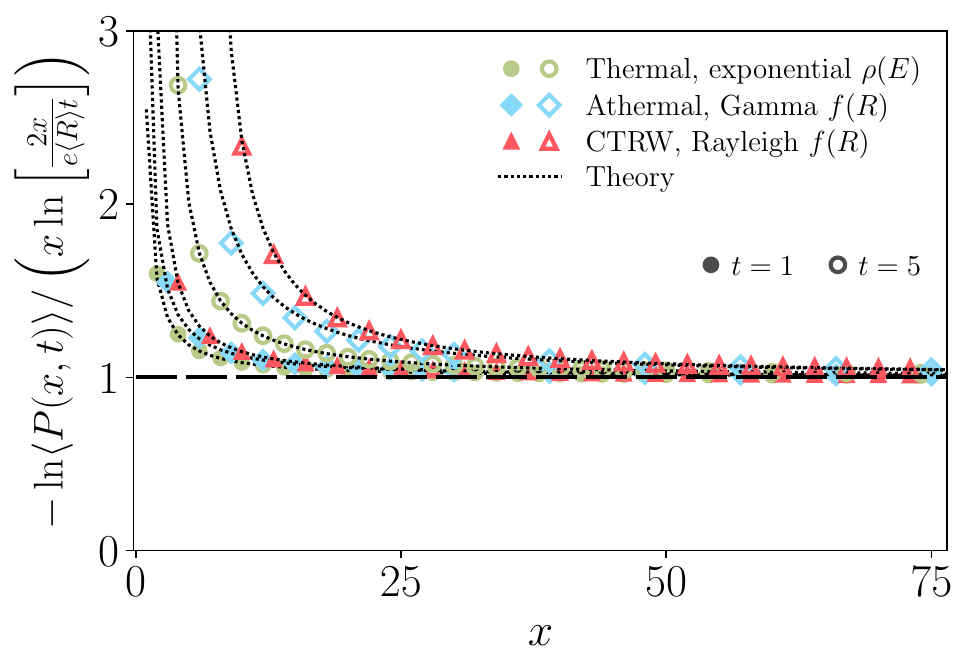}
    \caption{The log of the disorder-averaged probability $\langle P(x,t) \rangle$, obtained by importance sampling of the disorder (Appendix \ref{APP1}), divided by $x\ln[(2x)/(e \langle R \rangle t)]$, illustrating the validity of Eq.\,(\ref{eq:asymp-general}), and hence the Laplace-like behavior. This universal law is shown for three models at two times, $t=1$ (solid symbols) and $t=5$ (hollow symbols). Circles show a thermal model, the exponential density of states $\rho(E)$ with $T=T_g/2$. Diamonds show the athermal Gamma-rate model $f(R)$ with $\alpha=1/2$ and $r=1$. Triangles show the annealed CTRW of Sec.~\ref{SecCTRW}, where every site has the same waiting-time PDF $\langle\psi(\tau)\rangle$ given by Eq.~(\ref{eqann}). For the CTRW we used the Rayleigh rates of Table\,\ref{tab:energy_densities} with $r=1$, which gives $f(R)=2Re^{-R^2}$. Its propagator was obtained by numerical inversion of the Montroll-Weiss formula~\cite{Montroll1965}. The models are detailed in Table\,\ref{tab:energy_densities} and in Appendix \ref{APP1}. In all three cases the ratio approaches unity. This holds for thermal and athermal rates, for quenched and annealed disorder, and for anomalous long-time diffusion (the two quenched models) as well as normal diffusion (the CTRW). %
    The meaningful correction due to the backtracking paths (black-dotted line), found in Eq.\,(\ref{LBT}) for the quenched models and in Eq.\,(\ref{eqRW}) for the CTRW, shows excellent agreement already for intermediate values of $x$.}
    \label{fig:px-asymp}
\end{figure}

We study diffusion in disordered trap landscapes under the assumption that the positive integer moments of the rates, $\langle R^q\rangle$, remain finite. Under this mild condition, our main conclusion concerning the generic emergence of Laplace-like tails applies to a broad class of rate distributions $f(R)$.

\subsection{Thermal models}
\label{SecThermal}

For concreteness, in part of the examples below we consider rates of thermal origin, controlled by the system temperature $T$. Nevertheless, our main conclusions do not depend on whether the hopping is activated by a thermal bath, generated in a more general nonequilibrium setting \cite{woillez2020,Patel2026}, or introduced phenomenologically in an effective coarse-grained description. In the thermal case, we adopt the standard Arrhenius form
\begin{equation}
R_x=r\exp(-E_x/T),
\label{EqArr}
\end{equation}
which relates the escape rate from trap $x$ to its depth $E_x>0$, where $r$ is a microscopic attempt frequency \cite{Hangi1990,Kumar2024} and the Boltzmann constant is set to unity. The parameter $r$ sets the microscopic time scale and is taken to be unity in our numerical examples. The trap energies $E_x$ are assumed to be independent random variables drawn from a density of states $\rho(E)$ \cite{Bouchaud1990,Denny2003}. However, this interpretation is not required by the general framework: the variables $R_x$ may equally be regarded as positive random transition rates arising from structural disorder, kinetic heterogeneity, quenched environmental variability, or a coarse-grained description in which their microscopic origin is left unspecified.

The particular disorder models investigated in the examples of this work are summarized in Table\,\ref{tab:energy_densities}. An important issue is therefore to understand which qualitative features of the underlying disorder distribution, whether expressed in terms of $\rho(E)$ or directly through $f(R)$, govern the onset of Laplace-like diffusion. In the context of glassy dynamics, widely used choices for $\rho(E)$ include exponential distributions \cite{Monthus1996,Bertin2003,Shafir2024}, which naturally generate broad trapping times, and Gaussian distributions \cite{Dyre1987,Bassler1987,Diezemann2011,Scalliet2021,Kalaj2026}, which arise in several models of disordered energy landscapes. For example, when $\rho(E)= \exp( - E/T_g)/T_g$ is an exponential function for $E>0$, the mean trap depth
is $\langle E \rangle = \int_0 ^\infty E \rho(E) {\rm d} E= T_g > 0$. $T_g$ is a measure of the disorder strength, in the sense that when $T<T_g$ one finds aging, ergodicity breaking, and anomalous diffusion \cite{Bouchaud1990,Monthus2003,Bertin2003,BenArous2005,Burov2011}.
Similarly, $\sigma_E$ and $E_{{\rm max}}$, defined in Table I for the
Gaussian and uniform densities of states $\rho(E)$, are measures
of the disorder strength, although for these models no phase with anomalous diffusion exists, since the disorder is weak compared with that of the exponential model.
Note that the Gaussian model is strictly a half Gaussian, since $E>0$. 
More importantly, one of our key results is that Laplace-like statistics emerge across systems with markedly different transport properties, including both strongly disordered systems exhibiting anomalous diffusion and weakly disordered systems whose mean-square displacement grows linearly in time.

\subsection{Athermal models}
\label{SecAthermal}

We also consider athermal models, in which the rates $R_x$ are drawn directly from a PDF $f(R)$, with no reference to an energy landscape or to a temperature. There are two reasons for this. In many systems the hopping rates are not set by thermal activation out of fixed traps \cite{woillez2020,Patel2026}, as discussed above, and such models test whether our results rely on the thermal origin of the rates or only on the statistics of $R_x$. The athermal models used below are listed in the lower block of Table\,\ref{tab:energy_densities}: Gamma rates, of which the exponential rates are the case $\alpha=1$, Rayleigh rates, and exponential rates shifted by a minimal rate $R_{\min}$. All moments $\langle R^q\rangle$ of these models are finite. In these models the rates can be arbitrarily large, whereas the thermal rates of Eq.~(\ref{EqArr}) satisfy $R\le r$. Hence none of them corresponds to a density of trap depths $\rho(E)$. Here $r$ and $\mu$ are scales of the rates and not upper bounds. The Gamma rates, in which a single parameter drives the long-time dynamics from normal to anomalous diffusion, are examined in detail in Sec.~\ref{SecGamma}.

\begin{table}[h!]
\centering
\resizebox{\linewidth}{!}{%
\renewcommand{\arraystretch}{1.25}%
\begin{tabular}{|c|c|c|}
\hline
\textbf{Thermal} & $\rho(E)$ ($E>0$) & $\langle R^q \rangle$ \\
\hline
Exponential & ${\frac{1}{ T_g} e^{-\frac{E}{ T_g}} } $ & $\frac{T}{T + q T_g}$ \\
\hline
Gaussian & $\sqrt{\frac{2}{\pi \sigma_E^2}}e^{-\frac{E^2}{2 \sigma_E^2}}$ & $e^{\frac{\sigma_E^2 q^2}{2  T^2}} \text{erfc}\left(\frac{\sigma_E \, q}{\sqrt{2}  T }\right)$ \\
\hline
Uniform & $\frac{1}{E_\mathrm{max}}$ \,, \, $E < E_\mathrm{max}$ & $\frac{1 - e^{-E_\mathrm{max} q/ T}}{E_\mathrm{max} q /  T}$ \\
\hline
\multicolumn{3}{c}{} \\[-4pt]
\hline
\textbf{Athermal} & $f(R)$ & $\langle R^q \rangle$ \\
\hline
Gamma & $\frac{R^{\alpha-1} e^{-R/r}}{\Gamma(\alpha)\, r^{\alpha}}$, \ $R>0$ & $r^q\,\frac{\Gamma(\alpha+q)}{\Gamma(\alpha)}$ \\
\hline
Exponential & $\frac{1}{r}\,e^{-R/r}$, \ $R>0$ & $r^q\, q!$ \\
\hline
Rayleigh & $\frac{2R}{r^{2}}\,e^{-R^{2}/r^{2}}$, \ $R>0$ & $r^q\,\Gamma\!\left(1+\frac{q}{2}\right)$ \\
\hline
Shifted exponential & $\frac{1}{\mu}\,e^{-(R-R_{\min})/\mu}$, \ $R>R_{\min}$ & $\sum_{j=0}^{q}\frac{q!}{(q-j)!}\,\mu^{j}R_{\min}^{q-j}$ \\
\hline
\end{tabular}}
\caption{Energy densities $\rho(E)$ and corresponding expressions for $\langle R^q \rangle$ for different distributions obtained using Eq. (\ref{EqArr}). The Boltzmann constant $k_B$ is set to unity and throughout the numerical examples we set $r=1$. The lower block lists the athermal models of Sec.~\ref{SecAthermal}, in which the rates themselves are drawn from $f(R)$.}
\label{tab:energy_densities}
\end{table}

\section{Direct path method and some main results}\label{SecMain}

Consider a particle starting at $0$ and observed at position $x$ at time $t$. The probability $P(x,t)$ accounts for all possible paths connecting these two points. For $x>0$, the path $0\rightarrow1\rightarrow2\rightarrow\cdots\rightarrow x$ is called the direct path. It describes a trajectory that reaches $x$ through consecutive hops in the same direction and remains there at time $t$. Let $\mbox{Prob}(\rightarrow)$ denote the probability of the direct path in the disordered system, and similarly let $\mbox{Prob}(1\ \mbox{backtracking})$ denote the total probability of trajectories containing a single backtracking event. The full propagator can then be decomposed according to trajectories,

\begin{equation}
\begin{split}
P(x,t) ={}& \mbox{Prob}(\rightarrow)
+ \mbox{Prob}(1\ \mbox{backtracking}) \\
&+ \mbox{Prob}(2\ \mbox{backtrackings})
+ \cdots .
\end{split}
\label{eqdecomp} 
\end{equation}
Clearly, 
\begin{equation}
P(x,t) > \mbox{Prob}(\rightarrow).
\label{eq04}
\end{equation}
Importantly, as discussed below, in the limit $x\to\infty$ at fixed $t$ we find
\begin{equation}
P(x,t)\sim \mbox{Prob}(\rightarrow).
\label{eq0666}
\end{equation}
Specifically, the single-backtracking contribution gives a relative correction of order $1/x$, as shown below.
Thus, the direct path determines the leading asymptotic behavior, while trajectories with a single backtracking event provide the leading correction. Our technical goal is therefore to calculate these two contributions. For very long times such trajectories are, of course, unlikely; however, our focus here is on the opposite regime of large displacement at fixed time. This mechanism relies on the jumps being to nearest neighbors, so that a large displacement requires many jumps. When large displacements can arise from single long jumps \cite{Vezzani2019}, for example for exponentially distributed jump lengths \cite{Pastore2014}, a different mechanism may dominate.

For simplicity, we assume that $x>0$, so that the relevant directed trajectories are those in which the particle moves only to the right. Along such a trajectory, the particle visits the traps labeled $0,1,\ldots,x$ in sequence and spends random waiting times, also called trapping times, $\{\tau_0,\tau_1,\ldots,\tau_x\}$ at these sites. The particle is in trap $x$ at time $t$ provided that the condition $\sum_{i=0}^{x-1}\tau_i < t < \sum_{i=0}^{x}\tau_i$ is met. To express this condition, we introduce the indicator function \cite{Godreche2001}
\[
\mathbb{I}\!\left(\sum_{i=0}^{x-1}\tau_i < t < \sum_{i=0}^{x}\tau_i\right),
\]
which is equal to $1$ when the inequality holds and $0$ otherwise. This condition means that by time $t$ the particle has already jumped from $x-1$ to $x$, but has not yet left the trap at $x$.

Taking the ensemble average over the waiting times $\{\tau_i\}$, which are independent but not identically distributed random variables with mean $1/R_i$, we obtain
\begin{equation}
\mbox{Prob}(\rightarrow)
=
\left(\frac{1}{2}\right)^x
\left\langle
\mathbb{I}\!\left(
\sum_{i=0}^{x-1}\tau_i < t < \sum_{i=0}^{x}\tau_i
\right)
\right\rangle_{\mathrm{WT}} .
\label{eq04a}
\end{equation}
Here, the factor $(1/2)^x$ is the probability that the particle makes $x$ successive jumps to the right, while the average depends on the fixed rates $\{R_0,\ldots,R_x\}$ for the given disorder realization in the interval $(0,x)$. Averaging Eqs.~(\ref{eq04}) and (\ref{eq04a}) over the disorder, namely over the random transition rates, then gives
\begin{equation}
\langle P(x,t) \rangle >
\langle \mbox{Prob}(\rightarrow) \rangle .
\label{eq05}
\end{equation}
Eq. (\ref{eq05}) therefore provides a general lower bound for $\langle P(x,t) \rangle$.
The bound becomes particularly useful for large $x$, where directed paths dominate the rare events responsible for large displacements, as we show below. 
One of our goals is to analyze Eq.~(\ref{eq04a}) and its ensemble average in the large-$x$ limit. 
A second goal is to extend this approach to include paths with a single backtracking. 
Although backtracking is not required for the leading exponential-like tails, incorporating such paths reveals important correlations between the diffusive dynamics and the underlying disorder.

 In particular, to leading order we will show 
\begin{equation}
\langle  \mbox{Prob} (\rightarrow) \rangle \sim
\exp\left[ - |x| \ln \left({ 2 |x| \over e \langle R \rangle t} \right) \right]
{ e^{ - {\langle R^2 \rangle t \over \langle R \rangle}}  \over 
\sqrt{ 2 \pi |x|} } \, ,
\label{eq08}
\end{equation}
where $e=2.718\ldots $  is the base of the natural logarithm. 
Eq. (\ref{eq08})
implies that only the first two moments $\langle R \rangle$ and $\langle R^2 \rangle$  of the random
 rates are needed. Using Eq. (\ref{EqArr}), for the thermal model, these moments are given by:
\begin{equation}
\langle R^q \rangle =  r^q  \int_{0} ^\infty \exp( - q E / T) \rho(E) {\rm d} E,
\label{eq09}
\end{equation}
with $q$ being a non-negative integer. 
Hence, the Laplace transform of the density of states, given by Eq. (\ref{eq09}), determines the moments
of the random rates and the large $x$ behavior
of the packet at large displacements.  This is very different from the typical large time limit of $\langle P(x,t) \rangle$ where
the mean time between jumps is important, as it determines the number of jumps using the law
of large numbers.  The moments $\langle R^q\rangle$, for typical density of states,
are given in Table I. 

Importantly, Eqs.~(\ref{eq0666}) and (\ref{eq08}) show that, for any disorder distribution $\rho(E)$ and at any temperature, the spatial packet exhibits an exponential-like decay, with logarithmic corrections in the exponent. These logarithmic corrections are difficult to detect experimentally and, as far as we know, have never been tested in the laboratory. Upon disorder averaging Eq.~(\ref{eq0666}), we obtain
\begin{equation}
\lim_{|x| \to \infty }
\frac{-\ln \langle P(x,t) \rangle}
{|x| \ln\left( \dfrac{2|x|}
{e\langle R\rangle t} \right)}
=1 ,
\label{eq:asymp-general}
\end{equation}
showing that the limiting law depends on the disorder only through the single parameter $\langle R\rangle$. This asymptotic form echoes Laplace's first law of errors.

In the companion Letter \cite{Letter26}, we derived an upper bound for $\ln \langle P(x,t) \rangle$ under the assumption that the local rates are bounded from above, using the dynamics of the corresponding ordered system. This complementary result provides an independent route to Eq.~(\ref{eq:asymp-general}) and further clarifies the conditions underlying its asymptotic validity.

Numerical results presented in Fig.~\ref{fig:px-asymp} clearly show that, for different types of disorder, thermal and athermal, and for an annealed CTRW (Sec.~\ref{SecCTRW}), the ratio on the left-hand side of Eq.~(\ref{eq:asymp-general}) approaches unity as $|x|\to\infty$. At finite $|x|$, however, the corrections are substantial. The main challenge is therefore to determine these finite-displacement corrections. Including trajectories with a single backtracking event, we find the general structure
\begin{equation}
\langle P(x,t)\rangle
=
\langle P_{\rm direct}(x,t)\rangle
\left[
1+\frac{A(t)}{|x|}
+O\left(\frac{1}{x^2}\right)
\right],
\label{eq:schematic-backtracking}
\end{equation}
where $A(t)$ contains both corrections to the direct-path contribution and terms generated by backtracking. Explicitly, we will show that
\begin{widetext}
\begin{equation}
        \langle P(x,t) \rangle \sim \underbrace{\frac{e^{-\frac{\langle R^2 \rangle}{\langle R \rangle}t}}{\sqrt{2 \pi |x|}} \exp\left[ - |x| \ln \left( { 2 |x| \over e \langle R \rangle t } \right) \right]}_{\text{Eq.~(\ref{eq08})}} \,  
        \left\{ 1 - \frac{1}{12 |x|} + \frac{t}{|x|} \left[ \frac{\langle R^2 \rangle -\langle R \rangle^2 }{\langle R \rangle} \right] + \frac{t^2}{|x|} \left[ \frac{\langle R^3 \rangle}{\langle R \rangle} -\frac{3}{4} \frac{\langle R^2 \rangle^2}{\langle R \rangle^2} \right] \right\} \, . \label{LBT}
\end{equation}
\end{widetext}
This formula is used in Fig. \ref{fig:px-asymp} capturing the approach to the asymptotic law,
it is one of the main results of the paper.
As demonstrated in the figure, it is valid both for thermal and athermal models.
Eq.~(\ref{LBT}) raises several questions. Why is the convergence to the asymptotic law so slow, with corrections of order $1/|x|$? What is the origin of the different $1/|x|$ terms? Which of them arise from correlations between the quenched environment and trajectories that revisit previously encountered sites? And to what extent can these corrections be reproduced by an annealed, CTRW-like description? We address these questions in the following sections.

Importantly, Eq.~(\ref{LBT}) identifies the moments of the local hopping rates that control the far-tail expansion. In particular, the leading behavior is governed by the mean rate $\langle R\rangle$. This is markedly different from the long-time behavior, which is controlled by the mean waiting time $\langle 1/R\rangle$. Eq.~(\ref{LBT}) also reveals a fundamental difference between ordered and disordered systems. In the ordered case, the variance of $R$ vanishes, and consequently the correction linear in $t$ is absent. We elaborate on this distinction below, beginning with the analysis of the ordered system.

\section{Ordered system}
\label{SecOrder}

Let us begin with the ordered system, which is exactly solvable. We first recap known results \cite{Wang2020} and then show explicitly that the direct-path principle holds. To this end, we derive an explicit expression for $\mbox{Prob}_{\rm ord} (\rightarrow)$ and compare it with $P_{\rm ord}(x,t)$, demonstrating the asymptotic relation
$P_{\rm ord} (x,t)\sim \mbox{Prob}_{\rm ord} (\rightarrow)$
in the absence of disorder.
 Strictly speaking, the propagator in the ordered system will be denoted by $P_{\rm ord} (x,t)$. Since no disorder is present throughout this section, however, we suppress the subscript and write simply $P(x,t)$, similarly for $\mbox{Prob}_{\rm ord}  (\rightarrow) $.

For an ordered system, all the rates $R_x$  are equal. 
Hence in this case we solve the master equation
for the probability of finding the walker at $x$ at time $t$
\begin{equation} 
\frac{\partial P (x,t)}{\partial t}= - r P(x,t) + {r \over 2}\left[  P(x-1,t) + P(x+1,t) \right] \, ,
\label{eqR01}
\end{equation}
where the initial condition is $P(0,0)=1$ and zero otherwise, 
indicating that the particle starts at $x=0$. 
Since the transition rate $r$ is uniform across all lattice points $x$, by symmetry, $P(x,t)= P(-x,t)$.   
Clearly, Eq.\,(\ref{eq01}) and Eq.\,(\ref{eqR01}) are the same when $R_x=r$.
Taking the discrete Fourier transform of $P(x,t)$, denoted by ${\tilde P} (k, t)$,
we obtain $\dot{\tilde{P} } (k,t) = - r(1 - \cos k )  \tilde{P}(k,t)$.
Solving this simple equation and applying the inverse Fourier transform 
\begin{equation}
P(x,t) = { 1 \over 2 \pi} \int_{-\pi} ^\pi \exp\left[ - i k x - r t( 1 - \cos k) \right] {\rm d} k .
\label{eqR02}
\end{equation}
Evaluating the integral, we get
\begin{equation}
P(x,t) = \exp( - r t) I_{|x|} ( r t )
\label{eqR02a}
\end{equation}
where $I_{\nu}(z)$
is the modified Bessel function.   
When time is long and $x$ is of order $\sqrt{ rt }$
\begin{equation}
P(x,t) \sim \frac{\exp\left( - x^2 \over 2 r t \right)}{\sqrt{2\pi r t}} 
\label{eqR02b}
\end{equation}
corresponding to normal diffusion as expected from the central limit theorem.

The case where $x$ is large and $t$ finite is related to the recent laboratory
observations, when exponential-like tails emerge. 
The asymptotic expansion of the modified Bessel function 
 for large orders $\nu$  and fixed real arguments $z\neq 0$
is given by \cite{NIST} 
\begin{equation}
I_\nu (z) \sim {1 \over \sqrt{ 2 \pi \nu} } \left( { e z \over 2 \nu} \right)^\nu .
\label{eqR03}
\end{equation}
For large $|x|$ and fixed $t$,  we find an exponential-like decay
\begin{equation}
P(x,t) \sim \exp\left[ - |x| \ln \left(  { 2 |x| \over e r t} \right)\right] {  \exp\left( - r t \right)\over \sqrt{2 \pi |x|} } .
\label{eqR03b}
\end{equation}
Experimental studies typically plot $\ln[P(x,t)]$, hence reformulating, we have the Laplace-like tails
\begin{equation}
\lim_{|x| \to \infty} { - \ln P(x,t) \over |x| \ln\left( \frac{ 2 |x|} {e r t} 
\right)} = 1.
\label{eqR05}
\end{equation}
This demonstrates the asymptotic behavior of $P(x,t)$ for large $|x|$.
This is the same as the formula valid for disordered systems, Eq. 
(\ref{eq:asymp-general}), when we take $\langle R \rangle=r$. 

 Eq. (\ref{eqR05}) is related to directed
paths, symbolized with $\rightarrow$. 
In the underlying stochastic process, let $Q(n;t)$  be the probability
of the number
of jumps $n$  made in the time interval $(0,t)$. For the ordered system, this satisfies the master equation
$\dot{Q}(n;t) = - r Q (n;t) + r Q (n-1; t)$, which yields
the Poisson 
distribution 
\begin{equation}
Q(n;t) = { (r t)^n \exp( - r t) \over n!}.
\label{eqR06}
\end{equation}
The probability of finding a direct path $\rightarrow$,
starting at $0$ and ending at $x>0$, namely a path that jumps 
through $0,1,2,3 ... x$, at random times,  is  
the probability of observing $|x|$ jumps, all in the same direction:
\begin{equation}
\mbox{Prob}(\rightarrow) = { (r t)^{|x|}  \exp\left( - r t \right) \over |x|!} \left( {1 \over 2}\right)^{|x|} .
\label{eqR07}
\end{equation}
We used the model's assumption that the probability of jumping left or right after waiting at any lattice
point is $1/2$. 
Using the Stirling approximation 
$|x|!\sim \sqrt{ 2 \pi |x|} ( |x|/e)^{|x|}$ for large $|x|$,
we obtain
\begin{equation}
\mbox{Prob}(\rightarrow) 
 \sim \exp\left[ - |x| \ln \left( { 2 |x| \over e r t } \right) \right]
{ e^{ - r t } \over \sqrt{ 2 \pi |x|} }
\label{eqR07b}
\end{equation}
or
\begin{equation}
\lim_{|x| \to \infty} { - \ln\mbox{Prob}(\rightarrow) \over |x| \ln\left( \frac{ 2 |x|} {e r t} 
\right)} = 1.
\label{eqR08}
\end{equation}
This exponential type of decay matches the result for $P(x,t)$ Eq. (\ref{eqR05}), 
leading to
the asymptotic relation
 $P(x,t) \approx \mbox{Prob} (\rightarrow)$ for large
$x$. 
Thus, the directed-path principle is demonstrated for the ordered model. 

Using the exact solution Eq.~(\ref{eqR02a}), the large-$|x|$ expansion of the Bessel function gives
\begin{equation}
\begin{split}
P(x,t)\sim {}&
\frac{e^{-rt}}{\sqrt{2\pi |x|}}
\exp\left[
-|x|\ln\left(\frac{2|x|}{ert}\right)
\right]
\\
&\times
\left[
1+\frac{1}{|x|}
\left(
\frac{r^2t^2}{4}-\frac{1}{12}
\right)
+O\left(\frac{1}{x^2}\right)
\right].
\end{split}
\label{eqR03corr}
\end{equation}
Here, the $1/12$ term originates from Stirling's expansion,
\begin{equation}
\frac{1}{x!} \sim
\frac{1}{\sqrt{2\pi x}}
\exp\left[-x\ln\left(\frac{x}{e}\right)\right]
\left(1-\frac{1}{12x}\right).
\end{equation}
The same $1/12$ term also appears in the propagator of the disordered system, Eq.~(\ref{LBT}). Equation~(\ref{eqR03corr}) is consistent with the general result, Eq.~(\ref{LBT}), upon setting $\langle R\rangle=r$, $\langle R^2\rangle=r^2$, and $\langle R^3\rangle=r^3$, as required for an ordered system. An important distinction between the ordered and disordered cases is the appearance, in the latter, of a correction proportional to $t/|x|$. This correction vanishes identically in the ordered system.

We can understand the origin of the slowly decaying $1/|x|$ correction using the direct and single-backtracking paths in the ordered system. The direct path contains $|x|$ hops, whereas a path with a single backtracking event contains $|x|+2$ hops. The probabilities of making $|x|$ and $|x|+2$ hops up to time $t$ are given by the Poisson law, and their ratio is therefore
\begin{equation}
\frac{{\rm Prob}(|x|+2\ {\rm hops})}
{{\rm Prob}(|x|\ {\rm hops})}
=
\frac{(rt)^2}{(|x|+1)(|x|+2)}
\sim \frac{(rt)^2}{|x|^2}.
\end{equation}
On the other hand, there are of order $|x|$ possible locations for the single backtracking event. Thus, summing over these trajectories compensates one power of $|x|$, and the total single-backtracking contribution is of relative order $1/|x|$. The slow convergence to the direct-path result therefore has a simple origin: at large $|x|$ and fixed $t$, the statistical cost of two additional hops competes with the growing number of possible backtracking locations. This yields the $t^2/|x|$ correction in Eq.~(\ref{eqR03corr}). As noted above, in the disordered system an additional $t/|x|$ correction appears. Unlike the $t^2/|x|$ term, its origin cannot be understood from this simple counting argument. It comes from the direct path alone and is proportional to the variance of the rates, so it is also present in the annealed CTRW of Sec.~\ref{SecCTRW}. Only the $t^2/|x|$ term is modified by the correlations between the trajectory and the quenched rates.

\onecolumngrid

\section{Probability of not backtracking in a disordered system}
\label{SecNOT}

We now turn to the analysis of the disordered system. 
The key property of the directed path is that it does not backtrack, hence
the particle is visiting new traps as it propagates. Thus, sampled waiting times in a given realization of the disorder are 
non-correlated.
We evaluate the Laplace transform 
 of the probability of finding a directed path at position \( x \) at time \( t \) using
Eq. (\ref{eq04a}).
Consider the direct path starting at \(0\). Let the trapping times in the states along this path be \(\tau_0, \tau_1, \cdots\). These random trapping times are constrained by the measurement time:
\begin{equation}
t = \tau_0 + \tau_1 + \cdots + \tau_x^{*}.
\label{eqSM01}
\end{equation}
Since the particle is at the \(x\) trap at time \(t\), the dwelling time \(\tau_x^{*}\) at \(x\) does not end with a jump; instead, it ends when the external clock reaches \(t\). In related problems, the time $\tau_x^{*}$ is called the backward recurrence time \cite{Godreche2001}.

It is useful to define the jumping moments when the particle hops from one trap to its nearest neighbors. The process starts at \(t=0\), and jumps take place at times \( t_1=\tau_0\), \(t_2=\tau_0 + \tau_1\), etc. In particular \(t_{x-1}=\sum_{a=0}^{x-1} \tau_{a}< t\) and hence \(\tau_x^{*} = t - t_{x-1}\). We will also use the transition time of the event taking place at time \(t_x = \sum_{a=0}^{x} \tau_{a}\) which is clearly larger than \(t\).
 The process under study is Markovian as described by the master equation (\ref{eq01}), hence the set of waiting times \(\tau_a\), with $a=0,1, ...x$ , are independent yet non-identically distributed exponential random variables
\begin{equation}
\psi_a (\tau_a) = R_a \exp( - R_a \tau_a),
\label{eqSM03}
\end{equation}
 and later we will use the Laplace transform
\begin{equation}
\hat{\psi}_a(s) = \int_{0} ^\infty  \psi_a (\tau_a ) \exp( - s \tau_a) \, \mathrm{d } \tau_a
= \frac{R_a}{R_a + s}.
\label{eq:waiting-time-dist-laplace}
\end{equation}
Rewriting Eq. (\ref{eq04a}) in terms of jump times
\begin{equation}
\mbox{Prob} (\rightarrow) = \left( {1 \over 2} \right)^x \langle \mathbb{I} (t_{x-1} < t < t_x) \rangle_{{\rm WT}}
\label{eqSM05}
\end{equation}
with \(t_0 = 0\). The brackets denote an average over the waiting times  \(\tau_0, \tau_1, \cdots\), namely,
\begin{equation}
\mbox{Prob} (\rightarrow)  = \left( {1 \over 2} \right)^x \left[ \int_0^{\infty} R_0 \exp(-R_0 \tau_0) \, \mathrm{d} \tau_0 \cdots \int_0^{\infty} R_x \exp(-R_x \tau_x) \, \mathrm{d} \tau_x \right] \mathbb{I}(t_{x-1} < t < t_x).
\label{eqSM06}
\end{equation}
We now study the Laplace transform \(t \to s\) of this expression, denoted 
\begin{equation}
\widehat{\mbox{Prob}} ( \rightarrow) = \int_0 ^\infty \exp( - st) \mbox{Prob}( \rightarrow) {\rm d} t
.
\end{equation}
Using
\begin{equation}
\int_{0}^{\infty} \exp(-st) \mathbb{I}(t_{x-1} < t < t_x) \, \mathrm{d} t = \frac{\exp(-st_{x-1}) - \exp(-st_x)}{s}
\label{PeqSM07}
\end{equation}
and the definitions of \(t_x\) and \(t_{x-1}\), we find
\begin{equation}
\widehat{\mbox{Prob}}\left( \rightarrow \right) = \left( {1 \over 2} \right)^x \left\langle \frac{\exp\left[-s(\tau_0 + \tau_1 + \cdots + \tau_{x-1})\right] - \exp\left[-s(\tau_0 + \tau_1 + \cdots + \tau_x)\right]}{s} \right\rangle_{{\rm WT}}
\label{eqSM08}
\end{equation}
The waiting times are independent random variables, and the averaging gives
\begin{equation}
\widehat{\mbox{Prob}}\left( \rightarrow \right) = \left( { 1 \over 2 } \right)^x
 \frac{\left(\prod_{a=0}^{x-1} \frac{R_a}{R_a + s} - \prod_{a=0}^{x} \frac{R_a}{R_a + s}\right)}{s}, 
\label{eq:direct-path-laplace-1}
\end{equation}
where we used Eq. (\ref{eq:waiting-time-dist-laplace}).
This expression is sensitive to the set of rates
in the system. 

We now average over disorder using the assumption that the rates
are independent and identically distributed random variables.
We define
\begin{equation}
\langle \hat{\psi}(s) \rangle
\equiv
\left\langle \frac{R_a}{R_a+s}\right\rangle
=
\int_0^\infty f(R)\frac{R}{R+s}\,{\rm d}R .
\label{eq:avg-psi-s}
\end{equation}
If the maximum rate is the microscopic rate $r$, then
$f(R)=0$ for $R>r$, and the upper limit of integration in
Eq.~(\ref{eq:avg-psi-s}) can be replaced by $r$.
For the trap model, where the rates are given by the Arrhenius law
Eq.~(\ref{EqArr}),
\begin{equation}
\langle \hat{\psi}(s) \rangle
=
\int_0^\infty {\rm d}E\,\rho(E)\,
\frac{1}{1+(s/r)e^{E/T}}.
\end{equation}
Using Eq.~(\ref{eq:direct-path-laplace-1}),
the Laplace transform of $\langle \mbox{Prob}(\rightarrow)\rangle$ is
\begin{equation}
\langle \widehat{\mbox{Prob}}(\rightarrow) \rangle
=
\left(\frac{1}{2}\right)^x
\frac{1-\langle \hat{\psi}(s)\rangle}{s}
\left[\langle \hat{\psi}(s)\rangle\right]^x .
\label{eq07}
\end{equation}
Here, $\langle \hat{\psi}(s)\rangle$ is the Laplace transform of the
disorder-averaged waiting-time PDF
\begin{equation} 
\langle \psi(\tau)\rangle
=
\int_0^\infty R e^{-R\tau} f(R)\,{\rm d}R .
\label{eqann}
\end{equation}
This quantity will also appear later in the annealed version of the model,
namely the CTRW.

\subsection{ $\langle P (\rightarrow) \rangle$ for large $x$}

We now find the asymptotic limit using the saddle-point method.
The leading-order saddle-point approximation is standard, but it is insufficient to capture the phenomenon of interest. We must therefore compute the subleading corrections, which in the present problem require a considerably more involved analysis. Although the derivation is technical, these corrections are essential for revealing the underlying mechanism of the Laplace-like regime and are therefore presented in detail. Readers interested primarily in the main physical results may proceed directly to Eq.\,(\ref{eq:prob-direct-full}).

    To calculate the inverse of the Laplace transform, we will make use of the Mellin integral, that is,
    \begin{align}
            \langle \mathrm{Prob}(\to) \rangle &= \int_{0^+ -i \infty}^{0^+ +i \infty} \frac{ds}{2\pi i} \frac{e^{st}}{2^x} \left( \frac{1 - \ps{s}}{s} \right)  \ps{s}^x  \, . \label{eq:inverse-Laplace-before-g}
    \end{align}
    In the large-$x$ limit, we can perform the integral in the previous equation using the method of the steepest descent or the saddle-point approximation \cite{Daniels1954}. This method consists of deforming the integration path in the complex plane so that it crosses a saddle point $s^*$, which is on the real line. As is well known, in this new path, the largest contribution to the integral comes from the vicinity of $s^*$.

    We re-write Eq.\,(\ref{eq:inverse-Laplace-before-g}) as
    \begin{align}
            \langle \mathrm{Prob}(\to) \rangle &= \frac{1}{2^x} \int_{s^* -i \infty}^{s^* +i \infty} \frac{ds}{2\pi i} e^{g(s)}  \, , \label{eq:g(s)-int-def}
    \end{align}
    where the integration is performed on the new path and the function $g(s)$ is defined, explicitly, as
    \begin{align}
        g(s) \equiv s t + x \ln \ps{s} + \ln \left[1 - \ps{s} \right] - \ln s \, .  \label{eq:g(s)-direct-def}
    \end{align}
    The saddle point must satisfy $g'(s^*) = 0$. Since the largest contribution to the integral comes from the vicinity of $s^*$, we can expand the auxiliary function $g(s)$ as
    \begin{align}
        g(s) \approx & g(s^*) + \frac{g^{(2)}(s^*)}{2!}(s-s^*)^2 + \frac{g^{(3)}(s^*)}{3!}(s-s^*)^3 + \nonumber \\
        & +\frac{g^{(4)}(s^*)}{4!}(s-s^*)^4 \, .
    \end{align}
    Here we have included terms up to fourth-order and we will show later why they are important for first order corrections for $\langle P(x,t)\rangle$. 
    Plugging the expansion in the previous equation into Eq.\,(\ref{eq:g(s)-int-def}), and performing the change of variable $i z = (s-s^*)$ we write
    \begin{align}
        \langle \mathrm{Prob}(\to) \rangle = \frac{1}{2^x}\int_{s^* - i \infty}^{s^* + i \infty} \frac{ds}{2 \pi i} e^{g(s)} &\approx \frac{e^{g(s^*)}}{2^x} \int_{s^* - i \infty}^{s^* + i \infty} \frac{ds}{2 \pi i} e^{\frac{g^{(2)}(s^*)}{2} (s - s^*)^2 + \frac{g^{(3)}(s^*)}{6} (s - s^*)^3 + \frac{g^{(4)}(s^*)}{24} (s - s^*)^4 } \\
        &\approx \frac{e^{g(s^*)}}{2^x} \int_{-\infty}^{\infty} \frac{dz}{2 \pi} e^{-\frac{g^{(2)}(s^*)}{2} z^2 + \frac{g^{(3)}(s^*)}{6} \, i z^3 + \frac{g^{(4)}(s^*)}{24} z^4 } \, .
    \end{align}
    As usual, the integration path was selected to ensure that $g^{(2)}(s^*) > 0$. The derivatives at the extremum point scale with $x$, up to the leading order, as $g^{(n)}(s^*) \propto x^{1-n}$. This allows us to expand the $z^3$ and $z^4$ terms in the exponent, and perform the Gaussian integral, that is,
    \begin{align}
       \langle \mathrm{Prob}(\to) \rangle &\approx \frac{e^{g(s^*)}}{2^x} \int_{-\infty}^{\infty} \frac{dz}{2 \pi} e^{-\frac{g^{(2)}(s^*)}{2} z^2}\left\{ 1+ \frac{g^{(3)}(s^*)}{6} \, i z^3 + \frac{g^{(4)}(s^*)}{24} z^4 - \frac{g^{(3)}(s^*)^2}{72} z^6 \right\} \nonumber \\
        &\approx \frac{e^{g(s^*)} }{2^x\sqrt{2 \pi g^{(2)}(s^*)}} \left\{ 1 + \frac{g^{(4)}(s^*)}{8 g^{(2)}(s^*)^2} - \frac{5 g^{(3)}(s^*)^2}{24 g^{(2)}(s^*)^3} \right\} \, , \label{eq:prob-theo-general-expression}
    \end{align}
    where the $i z^3$ term is null due to symmetry. For large $x$, $g^{(4)}(s^*)/g^{(2)}(s^*)^2 \propto g^{(3)}(s^*)^2/g^{(2)}(s^*)^3 \propto 1/x$, and all extra terms in the expansion are, at least, of order $O(1/x^2)$. 
    
    Now we obtain an analytical expression for $\langle \mathrm{Prob}(\to) \rangle$ by solving Eq.\,(\ref{eq:inverse-Laplace-before-g}) in the asymptotic limit of large $x$.  The saddle point $s^*$ can be found by finding the critical point of $g(s)$, which is defined in Eq.\,(\ref{eq:g(s)-direct-def}), that is
    \begin{align}
        g'(s^*) = 0 \to t + x \frac{\langle \hat \psi ' (s^*) \rangle}{\langle \hat \psi (s^*) \rangle} - \frac{\langle \hat \psi ' (s^*) \rangle}{1 - \langle \hat \psi(s^*) \rangle } - \frac{1}{s^*} = 0 \, . \label{eq:g(s)-prime-null}
    \end{align}
    In the large-$x$ limit, the saddle point scales as $s^*\propto x$, so we require the large-$s$ asymptotic behavior of $\hat{\psi}(s)$. This differs from the small-$s$ limit commonly used to analyze related problems at long times \cite{Bouchaud1990,Metzler2000}. The distinction is physically important: in the present regime, the dynamics are governed by moments of the transition rate $R$, rather than by moments of the waiting time between successive jumps.
    
     From Eq.\,(\ref{eq:avg-psi-s}), in the limit of large $s$, we have
    \begin{align}
        \ps{s} &= \int_0^\infty f(R) \frac{R}{R+s} dR \nonumber \\ &\approx \int_0^\infty f(R) \left( \frac{R}{s} - \frac{R^2}{s^2} + \frac{R^3}{s^3} + O(s^{-4}) \right) dR \nonumber \\
        &\approx \frac{\Ra}{s} - \frac{\Rb}{s^2} + \frac{\Rc}{s^3} \, .
    \end{align}
    We plug the expression for $\ps{s}$ in the previous equation into Eq.\,(\ref{eq:g(s)-prime-null}) to find
    \begin{align}
       0 =& t - \frac{x+1}{s^*} + \frac{\langle R \rangle + x \frac{\langle R^2 \rangle}{\langle R \rangle}}{{s^*}^2} + \nonumber \\ &+ \frac{\langle R \rangle^2 - 2 \langle R^2 \rangle - \frac{x (2 \langle R \rangle \langle R^3 \rangle - \langle R^2 \rangle^2 )}{\langle R \rangle^2}}{{s^*}^3} + O({s^*}^{-4}) \, . \label{eq:g-prime-asym-s}
    \end{align}
    The saddle point can be expanded in a series in $x$, as
    \begin{align}
        s^* &\approx s_1 x + s_0 + \frac{s_{-1}}{x} + O(1/x^2) \, ,
    \end{align}
    where the values of $s_1$, $s_0$ and $s_{-1}$ can be found by plugging the previous equation into Eq.\,(\ref{eq:g-prime-asym-s}), to obtain an expression for $g'(s^*)$ as a series in $1/x$,
    \begin{align}
        g'(s^*) &\approx \left[ t - \frac{1}{s_1} \right] + \frac{1}{x}\left[ \frac{s_0}{s_1^2}  + \frac{\Rb}{\Ra s_1^2} - \frac{1}{s_1} \right] + O(x^{-2}) \, = 0 . \label{eq:series-s0-s1}
    \end{align}
    The values of $s_1$, $s_0$, and $s_{-1}$ are obtained by imposing that every order of $1/x$ in the previous equation be null independently. We will show next that, up to $1/x$ terms, $g(s^*)$ does not depend on $s_{-1}$.

    The values of $s_1$ and $s_0$ are obtained from Eq.\,(\ref{eq:series-s0-s1}) as
    \begin{align}
        s_1 = \frac{1}{t} \, \, \, , \, \, \,  s_0 = \frac{1}{t} - \frac{\Rb}{\Ra} \, , \label{eq:s0-s1}
    \end{align}
    leading to the expression for the saddle point
    \begin{align}
        s^* = \frac{x}{t} + \left[ \frac{1}{t} - \frac{\Rb}{\Ra} \right] + O(1/x) \, .
    \end{align}
    From Eq.\,(\ref{eq:g-prime-asym-s}), we find that the leading term of the $n$-th derivative of $g(s)$ at the saddle point is
    \begin{align}
        g^{(n \geq 2)}(s^*) \approx (-1)^n (n-1)!\, t^n x^{1-n}\, ,
    \end{align}
    and the correction term in Eq.\,(\ref{eq:prob-theo-general-expression}) of higher-order derivatives is
    \begin{align}
        \frac{g^{(4)}(s^*)}{8 g^{(2)}(s^*)^2} - \frac{5 g^{(3)}(s^*)^2}{24 g^{(2)}(s^*)^3} = \frac{\frac{6 t^4}{x^3}}{\frac{8 t^4}{x^2}} - \frac{5 \frac{4 t^6}{x^4}}{24 \frac{t^6}{x^3}} = - \frac{1}{12x} \, .
    \end{align}
    Finally, we write the leading term of Eq.\,(\ref{eq:prob-theo-general-expression}) as
    \begin{align}
        \frac{e^{g(s^*)} }{2^x\sqrt{2 \pi g^{(2)}(s^*)}} = \frac{e^{g(s^*) - \frac{1}{2} \ln g^{(2)}(s^*)} }{2^x\sqrt{2 \pi}} \, .
    \end{align}
    We will now expand the terms in the exponent to order $1/x$. The second term in the previous equation's exponent is straightforward to expand, we have $\ln g^{(2)}(s^*) \approx - 2 \ln (x/t) + \ln x - \frac{1}{x}$. The first term expansion is
     \begin{align}
        g(s^*) &\approx  - (x+1) \ln (s_1 x) +  x \left[ s_1 t + \ln \Ra  \right] + \left[s_0 t -  \frac{s_0}{s_1} - \frac{\Rb}{\Ra s_1} \right] \nonumber \\
        &+ \frac{1}{x}\left[ \frac{s_0^2}{2 s_1^2} + s_{-1} \left( t - \frac{1}{s_1} \right) + \frac{\Rb s_0}{\Ra s_1^2} + \frac{\Rc}{\Ra s_1^2} - \frac{\Rb^2}{2 \Ra^2 s_1^2} - \frac{s_0}{s_1} - \frac{\Ra}{s_1} \right] \, .\label{eq:expansion-gstar-s0-s1}
    \end{align}
    Note that the only term dependent on $s_{-1}$ is multiplied by $t - 1/s_1$, which is null when we replace the value of $s_1$ found in Eq.\,(\ref{eq:s0-s1}). We therefore omit the explicit expression for $s_{-1}$.

\begin{figure}
        \centering
        \includegraphics[width=0.8\linewidth]{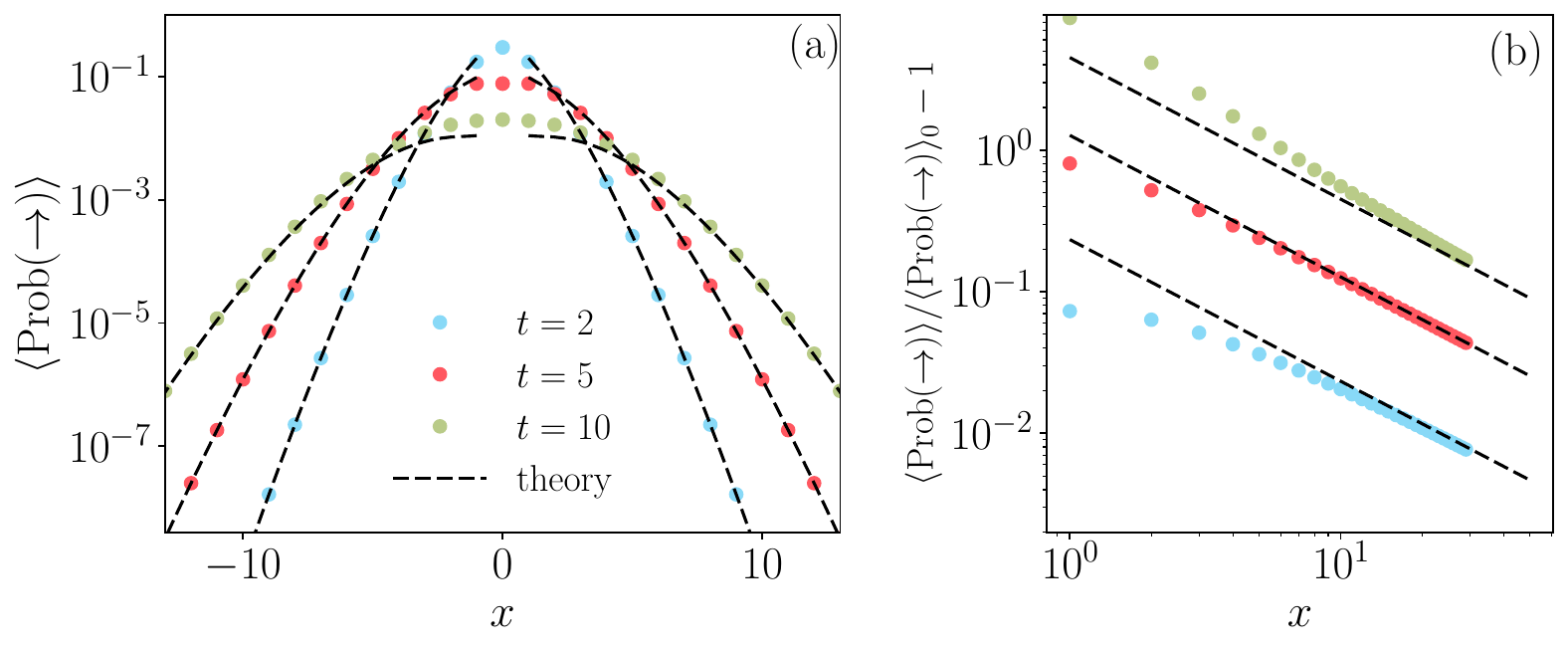}
        \caption{In panel (a): The average over disorder of the probability of the direct path $\langle \mathrm{Prob} (\to) \rangle$, obtained by numerically performing the inverse Laplace transform of Eq.\,(\ref{eq07}) versus the position $x$ for different times (shown in legend of panel (a), common for all panels). The dashed black line in panel (a) is our asymptotic theoretical expansion for large $x$ in Eq.\,(\ref{eq:prob-direct-full}). In panel (b): we show the relative difference between the numerical $\langle \mathrm{Prob} (\to) \rangle$ and the leading approximation $\langle \mathrm{Prob}(\to) \rangle_0$, Eq.\,(\ref{eq:leading-prob-direct}). The dashed black line is the first order correction in Eq.\,(\ref{eq:correction-prob-direct-leading}) divided by the leading term in Eq.\,(\ref{eq:leading-prob-direct}). We use the exponential density of states model defined in Table\,\ref{tab:energy_densities}, using $T=2 T_g$ and $r=1$, see further details in Appendix \ref{APP1}.}
        \label{fig:direct_2}
    \end{figure}

    Replacing $s_0$ and $s_1$ from Eq.\,(\ref{eq:s0-s1}) into Eq.\,(\ref{eq:expansion-gstar-s0-s1}) we find
    \begin{align}
        g(s^*) \approx  - (x+1) \ln \left(\frac{x}{t}\right) +  x \left[ 1 + \ln \Ra  \right] - \left[\frac{\Rb}{\Ra}t \right] + \frac{t^2}{x} \left[ \frac{\Rc}{\Ra} - \frac{\Rb^2}{\Ra^2} \right]  + \frac{t}{x}  \left[ \frac{\Rb - \Ra^2}{\Ra} \right] - \frac{1}{2x} \, ,
    \end{align}
    and finally, 
    \begin{align}
        \langle \mathrm{Prob}(\to) \rangle &\approx \frac{e^{- \frac{\Rb}{\Ra}t}}{\sqrt{2 \pi x}} \left( \frac{e \Ra t}{2 x} \right)^x  \left\{ 1 - \frac{1}{12x} + \frac{t}{x}  \left[ \frac{\Rb - \Ra^2}{\Ra} \right] + \frac{t^2}{x} \left[ \frac{\Rc}{\Ra} - \frac{\Rb^2}{\Ra^2} \right] \right\} \, . \label{eq:prob-direct-full}
    \end{align}
    For convenience, we highlight the leading order as
    \begin{align}
        \langle \mathrm{Prob}(\to) \rangle_0 = \frac{e^{- \frac{\Rb}{\Ra}t}}{\sqrt{2 \pi x}} \left( \frac{e \Ra t}{2 x} \right)^x \, , \label{eq:leading-prob-direct}
    \end{align}
    namely Eq. (\ref{eq08}), 
    with the first correction being
    \begin{align}
        \langle \mathrm{Prob}(\to) \rangle_1 = \langle \mathrm{Prob}(\to) \rangle_0 \left\{  \frac{t^2}{x} \left[ \frac{\Rc}{\Ra} - \frac{\Rb^2}{\Ra^2} \right]  + \frac{t}{x}  \left[ \frac{\Rb - \Ra^2}{\Ra} \right] - \frac{1}{12x} \right\} ,\label{eq:correction-prob-direct-leading}
    \end{align}
    and 
    \begin{align}
    \langle \mathrm{Prob}(\rightarrow) \rangle \sim \langle \mathrm{Prob}(\rightarrow) \rangle_0 + \langle \mathrm{Prob} (\rightarrow ) \rangle_1
    \end{align}
     Eq. (\ref{eq:leading-prob-direct}) is used in our main Eqs.
(\ref{eq:asymp-general},\ref{LBT}) which give the exponential-like leading term
of $\langle P (x,t) \rangle$.  Eq. (\ref{eq:correction-prob-direct-leading}) is needed for important corrections 
for $\langle P(x,t)\rangle$ discussed below, yet to remain consistent we need to find the contributions from backtracking paths. 
In Fig. \ref{fig:direct_2} we check this approximation of $\mbox{Prob}(\to)$ for the trap model
with exponential density of states and temperature twice as large as $T_g$. We show that 
the approximation works well
already for not too large $|x|$.

\begin{figure}
    \centering
    \includegraphics[width=\linewidth]{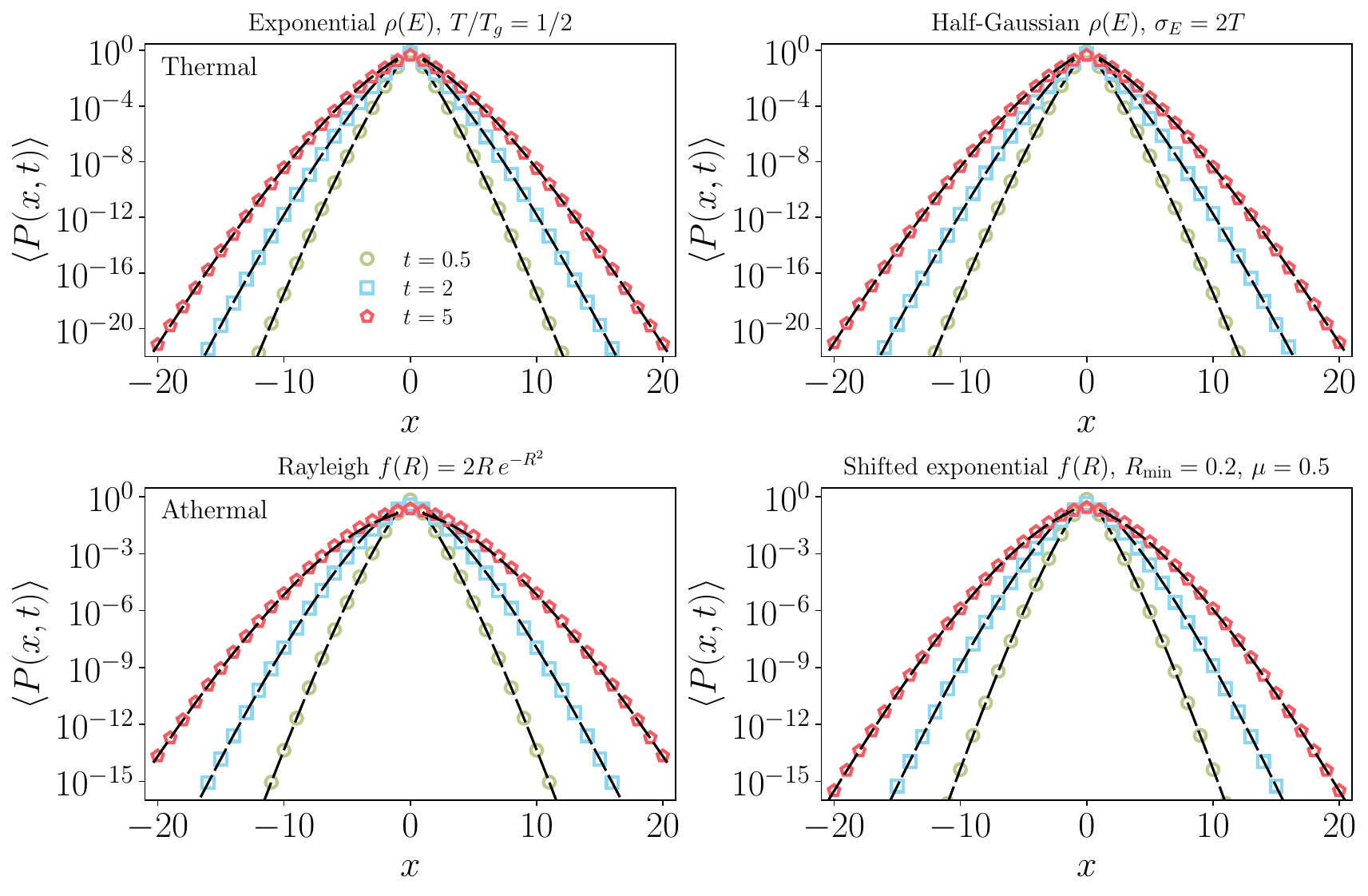}
    \caption{The disorder-averaged probability $\langle P(x,t) \rangle$ at $t=0.5$ (circles), $t=2$ (squares) and $t=5$ (pentagons) for two thermal (top row) and two athermal (bottom row) types of disorder, named above each panel and detailed in Table\,\ref{tab:energy_densities}, in units of $T=r=1$. The theoretical prediction, Eq.\,(\ref{eq:lower-bound-theory}) (dashed lines), is shown for comparison and exhibits excellent agreement with the data without fitting, irrespective of the type of disorder. This agreement persists for the exponential density of states with $T<T_g$ (top left), where the long-time diffusion is anomalous, and for the athermal rates (bottom row), which can be arbitrarily large and hence do not correspond to any density of trap depths $\rho(E)$. The data were obtained by importance sampling of the disorder (Appendix \ref{APP1}).}
    \label{fig:pxt-models}
\end{figure}

\section{Backtracking Paths} 
\label{SecBack} 

As shown in Fig.~\ref{fig:px-asymp}, the convergence of $\langle P(x,t)\rangle$ to $\langle \mathrm{Prob}(\to)\rangle$ is very slow for moderate values of $x$. We therefore calculate the leading corrections arising from indirect paths. Consider, for example, a path starting at the origin and ending at $x$,
$\{0,1,2,1,2,3,4,5,\ldots,x\}$. This path contains a single backtracking excursion, in which the sites $1$ and $2$ are visited twice, thereby forming a loop. More generally, such a backtracking excursion can occur at any position along the path connecting $0$ and $x$.
The following diagram represents a single-backtracking path, where the path moves to the right, makes a loop, and then continues to the right:
$\begin{array}{c}
            \includegraphics[scale=0.75]{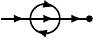}
            \end{array}$.
These paths can be used to improve our leading order expansion and show that the exponential decay is not merely a feature of direct paths. Here, the correlations between the trajectory and the disordered environment are crucial, unlike the direct path scenario.  Specifically, when resampling traps, the rate of escape from the trap at the first visit is the same as that at the second.
Note that we have two sites visited twice, except when the reversal takes place at the start or end of the path. The total number of single backtracking paths is $x+2$, while the number of paths where the loop is not at the edges is $x-1$. These paths represent the largest contribution allowing us to ignore the contribution of the edge path since $x$ is large. A complete description of all possible paths and further details can be found in the next subsection. 

Importantly, at large $x$ and fixed $t$, the leading and first subleading contributions to the probability of finding the particle at $x$ arise from paths with no backtracking and from single-backtracking paths, respectively. Using Eq.~(\ref{eqdecomp}), we find
\begin{equation}
\langle P (x,t) \rangle \sim  \left\langle \mbox{Prob} \left(\rightarrow\right ) \right\rangle + (x-1) \left\langle
\mbox{Prob} \left(   
\begin{array}{c}
            \includegraphics[scale=0.75]{zig_1.pdf}
            \end{array}
\right) \right\rangle \, 
\label{eq11}
\end{equation} 
valid for large $x$ when edge backtracking states discussed below can be neglected. 
A calculation presented in the next subsection yields the Laplace transform of the single backtracking path
contribution:
\begin{equation}
\left\langle \widehat{\mbox{Prob}}\left(
\begin{array}{c}
            \includegraphics[scale=0.75]{zig_1.pdf}
            \end{array}
\right) \right\rangle =  \frac{\langle \hat{\psi}(s)^2 \rangle^2 \langle \hat{\psi}(s) \rangle^{|x|-2}}{2^{|x|+2}}  \left( \frac{1 - \langle \hat\psi(s) \rangle}{s} \right) 
\label{eq12}
\end{equation} 
where $s$ is the Laplace conjugate of time $t$. 
Since in the backtracking paths, the particle will revisit some sites, we see that the previous formula depends on the square of $\hat{\psi}(s)$ averaged over the disorder
\begin{equation}
\langle \hat \psi (s)^2 \rangle = \left \langle {R^2 \over (s + R)^2 }\right\rangle = \int_0 ^\infty f(R){  R^2 \over  (s+R)^2} {\rm d} R.
\end{equation}
Neglecting correlations, which is a type of mean-field approach, these terms are replaced by $\langle \hat \psi (s)^2 \rangle = \langle \hat \psi (s) \rangle^2$, yet in general this type of approximation is not accurate unless
the system is ordered, namely when $f(R)$ is a delta function. 

Using a saddle-point method, valid for large $x$ we soon find that
\begin{equation}
\left\langle \mbox{Prob}\left(
\begin{array}{c}
            \includegraphics[scale=0.75]{zig_1.pdf}
            \end{array}
\right) \right\rangle \approx \frac{e^{-\frac{\langle R^2 \rangle}{\langle R \rangle}t}}{\sqrt{2 \pi |x|}} \left[ \frac{e \langle R \rangle t}{2 |x|} \right]^{|x|} \, \left[ \frac{\Rb t}{2 \Ra |x|} \right]^2 \, . \label{eq:one-zig-correction}
\end{equation} 
Eqs.\,(\ref{eq11},\ref{eq:one-zig-correction}) show that the contributions from single backtracking paths are by order $1/x$ smaller when compared with the leading contribution of the directed path $\langle\mbox{Prob}(\to)\rangle_0$ Eq.
(\ref{eq:leading-prob-direct}). 
Hence, to find an explicit formula and a consistent expansion using Eq.\,(\ref{eq11}), we need to correct Eq.\,(\ref{eq08}) to the same order. This is exactly the reason why we carried out the calculation in the previous section beyond the leading order, finding $\langle \mbox{Prob}(\to )_1\rangle$, Eq. (\ref{eq:correction-prob-direct-leading}). We now have all the ingredients needed to go beyond the general picture and derive a sharper result.

Summing all contributions, using Eqs.~(\ref{eq:prob-direct-full}, \ref{eq11}, \ref{eq:one-zig-correction}), we recover Eq.~(\ref{LBT}):
\begin{equation}
\langle P(x,t) \rangle \sim
\frac{e^{-\frac{\langle R^2 \rangle}{\langle R \rangle}t}}
{\sqrt{2 \pi |x|}}
\exp\left[
-|x| \ln\left(
\frac{2|x|}{e\langle R\rangle t}
\right)
\right]
\left\{
1-\frac{1}{12|x|}
+\frac{t}{|x|}
\left[
\frac{\langle R^2\rangle-\langle R\rangle^2}
{\langle R\rangle}
\right]
+\frac{t^2}{|x|}
\left[
\frac{\langle R^3\rangle}{\langle R\rangle}
-\frac{3}{4}
\frac{\langle R^2\rangle^2}{\langle R\rangle^2}
\right]
\right\}.
\label{eq:lower-bound-theory}
\end{equation}
The leading factor originates from the direct paths. The $t^0/|x|$ and
$t^1/|x|$ terms are subleading corrections to the direct-path contribution,
whereas the $t^2/|x|$ term receives contributions from both the direct paths
and single-backtracking trajectories. We thus find the exponential-like decay
together with three $1/|x|$ corrections proportional to $t^0$, $t^1$, and
$t^2$, respectively. The increasing importance of the $t^2/|x|$ contribution
with time reflects the growing role of backtracking and the resulting
correlations between the trajectory and the quenched environment.
Eq.~(\ref{eq:lower-bound-theory}) is an expansion in $1/|x|$ at fixed $t$. It requires the terms in the curly brackets to be small compared with unity, and the range of $|x|$ where this holds moves outward as $t^2$. When these terms are of order one, as for $t=5$ in Fig.~\ref{fig:px-asymp}, the expansion still follows the data but is less accurate than at $t=1$.

Eq.~(\ref{eq:lower-bound-theory}) is shown in
Fig.~\ref{fig:px-asymp} for the exponential density of states and the Gamma rates
listed in Table\,\ref{tab:energy_densities}, which also gives the corresponding
moments $\langle R\rangle$, $\langle R^2\rangle$, etc., in terms of the
parameters of the disorder. The approximation works well, while the approach
to the large-$|x|$ limit is slow because the corrections decay only as
$1/|x|$.

In Fig.~\ref{fig:pxt-models}, the theory is tested further by comparing
Eq.~(\ref{eq:lower-bound-theory}) with numerical results for
$\langle P(x,t)\rangle$ as a function of $x$ on a semilogarithmic scale.
Excellent agreement is obtained already at moderate $|x|$, provided the
$1/|x|$ corrections are retained. These corrections become negligible only
for very large $|x|$. The figure demonstrates that
Eq.~(\ref{eq:lower-bound-theory}) accurately describes the probability
distribution irrespective of whether the long-time dynamics is subdiffusive,
as for $T<T_g$, or normal, and irrespective of whether the rates are of thermal origin or are drawn directly from a PDF of rates $f(R)$ that allows arbitrarily large rates.

    \subsection{ $\langle P(x,t) \rangle$ including the contribution of single backtracking paths}

\begin{figure}
        \centering
        \includegraphics[width=0.9\linewidth]{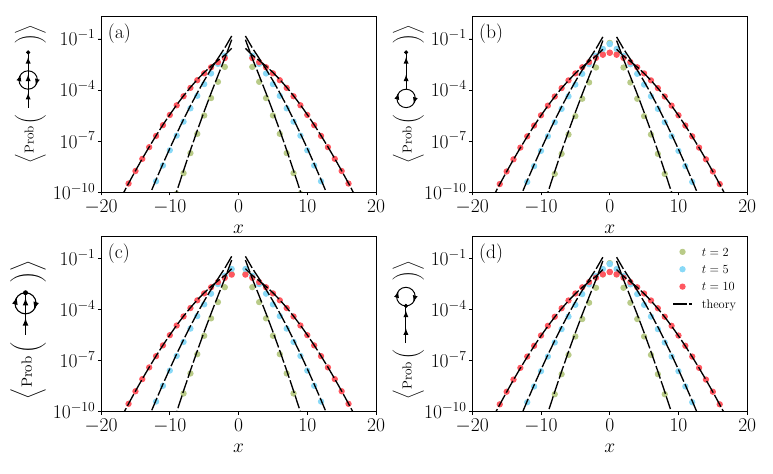}
        \caption{On the panels (a), (b), (c) and (d) we have the numerical probabilities Eqs.\,(\ref{eq:laplace-zig-1}), (\ref{eq:laplace-zig-2}), (\ref{eq:laplace-zig-3}) and (\ref{eq:laplace-zig-4}) respectively (symbols) for different times shown in the legend of panel (d), common for all panels. The dashed black lines represent the theoretical large $x$ approximation in Eqs.\,(\ref{eq:zig-theo-1}), (\ref{eq:zig-theo-2}), (\ref{eq:zig-theo-3}) and (\ref{eq:zig-theo-4}). We have used the exponential model defined
        in Table\,\ref{tab:energy_densities}, with $T=2T_g$. While all these contributions have the same order of magnitude, eventually only the term in panel (a) is important, as there are $x-1$ such terms, as explained in the text.}
        \label{fig:CONT}
    \end{figure}

 We now present the calculations of the contributions for $\langle P(x,t) \rangle$  from back tracking paths. 
    The total number of paths, given that the particle performed $n$ jumps, is given by the binomial coefficient $\binom{n}{{[n+x]}/{2}}$. The next corrections to $\langle P(x,t)\rangle$ come from paths with $n=x+2$ jumps, and there are $x+2$ possible combinations of these paths. Here, we show the four possible types of paths containing one zig-zag
    and present the corresponding diagrams: 
    \begin{itemize}
        \item[(a)] One zig-zag namely a backtracking loop in the middle of the path ($x-1$ possible paths):
        \begin{align}
            \textsc{Path} &= 0 \to 1  \to \cdots \to a \to a+1 \to a \to a+1 \to \cdots \to x \equiv \begin{array}{c}
            \includegraphics[scale=0.75]{zig_1.pdf}
            \end{array} \label{eq:zig-middle} \, \, .
        \end{align}
        \item[(b)] One zig at the start (1 possible path):
        \begin{align}
            \textsc{Path} &=  0 \to -1 \to 0 \to 1 \to 2 \to \cdots \to x \equiv  \begin{array}{c}
            \includegraphics[scale=0.75]{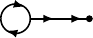}
            \end{array} \, \, .
        \end{align}
        \item[(c)] One back zig at the end (1 possible path):
        \begin{align}
            \textsc{Path} &= 0 \to 1 \to 2  \to \cdots \to x \to x-1 \to x \equiv  \begin{array}{c}
            \includegraphics[scale=0.75]{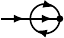}
            \end{array} \, \, .
        \end{align}
        \item[(d)] One forward zig at the end (1 possible path):
        \begin{align}
            \textsc{Path} &= 0 \to 1 \to 2  \to \cdots \to x \to x+1 \to x \equiv  \begin{array}{c}
            \includegraphics[scale=0.75]{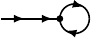}
            \end{array} \, \, .
            \label{eq:zig-end}
        \end{align}
    \end{itemize}
    We call this class of paths single-backtracking paths. 
    The assigned diagrams are a useful short-cut notation for paths. We now find the path probabilities and as before it is convenient to consider them in Laplace space and later invert the expressions
    to the time domain. Consider the one zig-zag path, Eq. (\ref{eq:zig-middle}). We denote $t_{x-1}$ the moment of time when the particle
    jumps to the trap on $x$. We have
    \begin{equation}
        t_{x-1} = \tau_0 + \tau_1 + \cdots \tau^{1} _a + \tau_{a+1} ^1 + \tau^{2} _a + \tau_{a+1} ^{2} + \cdots \tau_{x-1} 
        \end{equation}
Here $\tau_0$ and $\tau_1$ are the times spent in the traps at sites $0$ and $1$, respectively; these are independent random variables, and similarly for the other waiting times, except for those of the visits to $a$ and $a+1$. For the backtracking path under study the double visitation at sites $a$ and $a+1$ appears naturally. Now we have two pairs  of correlated random variables, the times spent at the trap at $a$ and at $a+1$, thus $\tau^1 _{a}$ and $\tau^2 _{a}$ are identically distributed and similarly for the waiting times at the trap on $a+1$. More specifically, they are exponentially distributed random variables with a common exponential PDF defined with the rates $R_a$ and $R_{a+1}$. The time $t_x$ is the first jump event taking place at a time larger than $t$ and $t_{x}= t_{x-1} + \tau_x$. The technique using the average over the indicator function can now be extended
    \begin{align}
\mathrm{Prob}\left( \begin{array}{c}
            \includegraphics[scale=0.75]{zig_1.pdf}
            \end{array} \right) =
\left( {1 \over 2} \right)^{x+2}  \langle \mathbb{I} (t_{x-1} < t < t_x) \rangle_{{\rm WT}}.
\label{eqZZ}
\end{align}
Specifically, the expression for the Laplace transform of the probability can be extended to the single backtracking paths.
    We take, for example, the path outlined in Eq.\,(\ref{eq:zig-middle}). In that case, the Laplace transform of the path probability, for a specific realization of disorder is
    \begin{align}
        \widehat{\mathrm{Prob}}\left( \begin{array}{c}
            \includegraphics[scale=0.75]{zig_1.pdf}
            \end{array} \right) = \frac{1}{2^{x+2}} \hat{\psi}_0(s) \hat{\psi}_1(s) \cdots \hat{\psi}_a(s) \hat{\psi}_{a+1}(s) \hat{\psi}_a(s) \hat{\psi}_{a+1}(s) \cdots \hat{\psi}_{x-1}(s) \left( \frac{1 - \hat{\psi}_x(s)}{s} \right) \, . \label{eq:example-zig-zag-path}
    \end{align}
    As we mentioned before, the distribution of waiting times of a given site $\psi_a(t) = R_a \, e^{- R_a t}$ depends on the local rate $R_a$, which in turn is a random variable and
     $\hat{\psi}_a(s)  = R_a/ (s + R_a)$. Unlike the direct path, the particles will now revisit previous sites. In the example in Eq.\,(\ref{eq:example-zig-zag-path}), sites $a$ and $a+1$ are revisited. Therefore, when we take the ensemble average, their contribution to the total Laplace transform is $\langle \hat\psi(s)^2 \rangle \geq \langle \hat\psi(s) \rangle^2$, with the equality holding for the ordered case.
    
    We extend this to all possible paths and, after averaging over the random rates, we write the expression for the Laplace transforms of the probabilities as
    \begin{align}
            \left\langle \widehat{\mathrm{Prob}}\left( \begin{array}{c}
            \includegraphics[scale=0.75]{zig_1.pdf}
            \end{array} \right) \right\rangle &= \frac{1}{2^{x+2}} \langle \hat{\psi}(s)^2 \rangle^2 \langle \hat{\psi}(s) \rangle^{x-2} \left( \frac{1 - \langle \hat\psi(s) \rangle}{s} \right) \, , \label{eq:laplace-zig-1} \\
            \left\langle \widehat{\mathrm{Prob}} \left( \begin{array}{c}
            \includegraphics[scale=0.75]{zig_2.pdf}
            \end{array} \right) \right\rangle  &= \frac{1}{2^{x+2}} \langle \hat{\psi}(s)^2 \rangle \langle \hat{\psi}(s) \rangle^{x} \left( \frac{1 - \langle \hat\psi(s) \rangle}{s} \right) \, , \label{eq:laplace-zig-2}
            \\
            \left\langle \widehat{\mathrm{Prob}} \left( \begin{array}{c}
            \includegraphics[scale=0.75]{zig_3.pdf}
            \end{array} \right) \right\rangle &= \frac{1}{2^{x+2}} \langle \hat{\psi}(s)^2 \rangle \langle \hat{\psi}(s) \rangle^{x-1} \left( \frac{\langle \hat{\psi}(s) \rangle - \langle \hat{\psi}(s)^2 \rangle}{s} \right) \, , \label{eq:laplace-zig-3} \\
            \left\langle \widehat{\mathrm{Prob}} \left( \begin{array}{c}
            \includegraphics[scale=0.75]{zig_4.pdf}
            \end{array} \right) \right\rangle &= \frac{1}{2^{x+2}} \langle \hat{\psi}(s) \rangle^{x+1} \left( \frac{\langle \hat{\psi}(s) \rangle - \langle \hat{\psi}(s)^2 \rangle}{s} \right) \, . \label{eq:laplace-zig-4}
    \end{align}
    Here, Eq. (\ref{eq:laplace-zig-1})  recovers the previously discussed Eq. (\ref{eq12}).
    We calculate the Laplace inverse through the same method as we used for the direct path in the previous section. First, we re-write,
    \begin{align}
            \left\langle \mathrm{Prob}\left( \begin{array}{c}
            \includegraphics[scale=0.75]{zig_1.pdf}
            \end{array} \right) \right\rangle &= \frac{1}{2^{x+2}} \int_{0^+ -i \infty}^{0^+ +i \infty} \frac{ds}{2\pi i} e^{g_1(s)} \, , \\
             \left\langle \mathrm{Prob}\left( \begin{array}{c}
            \includegraphics[scale=0.75]{zig_2.pdf}
            \end{array} \right) \right\rangle &=  \frac{1}{2^{x+2}} \int_{0^+ -i \infty}^{0^+ +i \infty} \frac{ds}{2\pi i} e^{g_2(s)} \, ,
            \\
            \left\langle \mathrm{Prob}\left( \begin{array}{c}
            \includegraphics[scale=0.75]{zig_3.pdf}
            \end{array} \right) \right\rangle &= \frac{1}{2^{x+2}} \int_{0^+ -i \infty}^{0^+ +i \infty} \frac{ds}{2\pi i} e^{g_3(s)} \, , \\
            \left\langle \mathrm{Prob}\left( \begin{array}{c}
            \includegraphics[scale=0.75]{zig_4.pdf}
            \end{array} \right) \right\rangle &=  \frac{1}{2^{x+2}} \int_{0^+ -i \infty}^{0^+ +i \infty} \frac{ds}{2\pi i} e^{g_4(s)} \, ,
    \end{align}
    with the auxiliary functions being
    \begin{align}
        g_1(s) &\equiv s t + (x-2) \ln \langle \hat{\psi}(s) \rangle + 2 \ln \langle \hat{\psi}(s)^2 \rangle + \ln \left[ 1 - \langle \hat{\psi}(s) \rangle \right] - \ln s \, , \\
        g_2(s) &\equiv s t + x \ln \langle \hat{\psi}(s) \rangle + \ln \langle \hat{\psi}(s)^2 \rangle + \ln \left[ 1 - \langle \hat{\psi}(s) \rangle \right] - \ln s \, , \\
        g_3(s) &\equiv  s t + (x-1) \ln \langle \hat{\psi}(s) \rangle + \ln \langle \hat{\psi}(s)^2 \rangle + \ln \left[ \langle \hat{\psi}(s) \rangle - \langle \hat{\psi}(s)^2 \rangle \right] - \ln s \, , \\
        g_4(s) &\equiv s t + (x+1) \ln \langle \hat{\psi}(s) \rangle  + \ln \left[ \langle \hat{\psi}(s) \rangle - \langle \hat{\psi}(s)^2 \rangle \right] - \ln s \, .
    \end{align}
    We expand the saddle point corresponding to the different paths as an asymptotic series in the large-$x$ limit, $s^* \approx s_1 x + s_0 \,$ .
    In this regime, the large-$s$ behavior is given explicitly by
    \begin{align}
        \langle \hat\psi(s)^2 \rangle \approx \frac{\Rb}{s^2} - \frac{2 \Rc}{s^3} \, .
    \end{align}
    Up to order $1/x$, the saddle points associated with the different paths coincide. The coefficients $s_1$ and $s_0$ can be determined from the saddle-point condition
    \begin{align}
        g_i'(s^*) \approx \left[t - \frac{1}{s_1} \right] + \frac{1}{x} \left[ \frac{s_0}{s_1^2} + \frac{\Rb}{\Ra s_1^2} - \frac{3}{s_1}  \right] + O(1/x^2) = 0 \, ,
    \end{align}
    which leads to
    \begin{align}
        s_1 = \frac{1}{t} \, , \qquad s_0 = \frac{3}{t} - \frac{\Rb}{\Ra} \, .
    \end{align}
    This allows us to write the value of the auxiliary functions $g_i$'s at the saddle point, up to order $1/x$, as
    \begin{align}
        g_1(s^*) &\approx  - (x+1) \ln \left( \frac{x}{t} \right) + x[1 + \ln \Ra] - \left[ \frac{\Rb}{\Ra}t \right] + 2 \ln \left( \frac{\Rb t}{\Ra x} \right) \\
        g_2(s^*) &\approx  - (x+1) \ln \left( \frac{x}{t} \right) + x[1 + \ln \Ra] - \left[ \frac{\Rb}{\Ra}t \right] + \ln \left( \frac{\Rb t^2}{x^2} \right) \\
        g_3(s^*) &\approx  - (x+1) \ln \left( \frac{x}{t} \right) + x[1 + \ln \Ra] - \left[ \frac{\Rb}{\Ra}t \right] + \ln \left( \frac{\Rb t^2}{x^2} \right) \\
        g_4(s^*) &\approx  - (x+1) \ln \left( \frac{x}{t} \right) + x[1 + \ln \Ra] - \left[ \frac{\Rb}{\Ra}t \right] + 2 \ln \left( \frac{\Ra t}{x} \right) \, .
    \end{align}
    The probability contribution from each single backtracking path is calculated using
    \begin{align}
        \frac{1}{2^{x+2}} \int_{0^+ -i \infty}^{0^+ +i \infty} \frac{ds}{2\pi i} e^{g_i(s)} \approx \frac{1}{2^{x+2}} \frac{e^{g_i(s^*)}}{\sqrt{2\pi g_i''(s^*)}} \, ,
    \end{align}
    where $g_i''(s^*) = t^2/x$. The complete asymptotic expressions for the probabilities are
    \begin{align}
            \left\langle \mathrm{Prob}\left( \begin{array}{c}
            \includegraphics[scale=0.75]{zig_1.pdf}
            \end{array} \right) \right\rangle & \approx  \frac{e^{-\frac{\langle R^2 \rangle}{\langle R \rangle}t}}{\sqrt{2 \pi x}} \left[ \frac{e \langle R \rangle t}{2 x} \right]^x \, \left[ \frac{\Rb t}{2 \Ra x} \right]^2 + O(1/x^3) \, , \label{eq:zig-theo-1} \\
             \left\langle \mathrm{Prob}\left( \begin{array}{c}
            \includegraphics[scale=0.75]{zig_2.pdf}
            \end{array} \right) \right\rangle & \approx \frac{e^{-\frac{\langle R^2 \rangle}{\langle R \rangle}t}}{\sqrt{2 \pi x}} \left[ \frac{e \langle R \rangle t}{2 x} \right]^x \, \frac{\Rb t^2}{4 x^2} + O(1/x^3) \, ,
            \label{eq:zig-theo-2}  \\
            \left\langle \mathrm{Prob}\left( \begin{array}{c}
            \includegraphics[scale=0.75]{zig_3.pdf}
            \end{array} \right) \right\rangle & \approx  \frac{e^{-\frac{\langle R^2 \rangle}{\langle R \rangle}t}}{\sqrt{2 \pi x}} \left[ \frac{e \langle R \rangle t}{2 x} \right]^x \, \frac{\langle R^2 \rangle t^2}{4 x^2} + O(1/x^3) \, , \label{eq:zig-theo-3} \\
            \left\langle \mathrm{Prob}\left( \begin{array}{c}
            \includegraphics[scale=0.75]{zig_4.pdf}
            \end{array} \right) \right\rangle & \approx  \frac{e^{-\frac{\langle R^2 \rangle}{\langle R \rangle}t}}{\sqrt{2 \pi x}} \left[ \frac{e \langle R \rangle t}{2 x} \right]^x \, \left[ \frac{\Ra t}{2 x} \right]^2 + O(1/x^3) \, \label{eq:zig-theo-4}  .
    \end{align} 
    Here Eq. (\ref{eq:zig-theo-1}) recovers Eq. (\ref{eq:one-zig-correction}).  
    The probabilities for the four types of paths are compared with numerics in Fig. \ref{fig:CONT} using an exponential density of states $\rho(E)$. 
    From the previous set of equations, we see that the probability contribution from the single backtracking paths is of order $1/x^2$ smaller than the leading contribution from the direct path. The largest contribution, for large $x$, comes from the first path, the path with a zig-zag in the middle of the trajectory 
    $\begin{array}{c}
           \includegraphics[scale=0.75]{zig_1.pdf}
            \end{array}$.  
This is due to the fact that there are $x-1$ possible such paths, leading to a complete contribution of order $1/x$, which is the same order of the first correction to the direct path, see Eqs.\,(\ref{eq:prob-direct-full},\ref{eq11}). Using Eqs.\,(\ref{eq:prob-direct-full},\ref{eq11}) and (\ref{eq:zig-theo-1}), our main asymptotic theoretical result for $\langle P(x,t) \rangle$
            Eq. (\ref{LBT}) is recovered.

\section{Athermal rates and the anomalous-diffusion regime}
\label{SecGamma}

In this section we examine in more detail one athermal model, to show that nothing in the preceding analysis depends on the thermal origin of the rates. The rates are drawn directly from the Gamma density
\begin{equation}
f(R)=\frac{R^{\alpha-1}e^{-R/r}}{\Gamma(\alpha)\,r^{\alpha}} , \qquad
\langle R^q\rangle = r^q\,\frac{\Gamma(\alpha+q)}{\Gamma(\alpha)} ,
\label{eq:gamma-rates}
\end{equation}
so that $\langle R\rangle=\alpha r$, $\langle R^2\rangle=\alpha(\alpha+1)r^2$ and $\langle R^3\rangle=\alpha(\alpha+1)(\alpha+2)r^3$. The derivation of Secs.~\ref{SecNOT} and \ref{SecBack} uses $f(R)$ only through these moments, so Eq.~(\ref{LBT}) should describe the model with Gamma rates as it describes the thermal ones. The test is not a trivial one: in the thermal models the rates are bounded, $R\le r$, whereas the Gamma rates are unbounded, so that the fast end of $f(R)$, which sets the moments entering Eq.~(\ref{LBT}), is qualitatively different. In addition, the model exhibits a transition from normal diffusion to subdiffusion at $\alpha=1$. The mean waiting time $\langle 1/R\rangle=1/[(\alpha-1)r]$ is finite only for $\alpha>1$, where the long-time dynamics is normal, $\langle x^2\rangle\simeq t/\langle 1/R\rangle=(\alpha-1)rt$. For $\alpha<1$ it diverges and the one-dimensional quenched trap model is subdiffusive, $\langle x^2\rangle\sim t^{\xi}$ with $\xi=2\alpha/(1+\alpha)$ \cite{Bouchaud1990,Monthus2003,BenArous2005}, while $\alpha=1$ is the marginal case $\langle x^2\rangle\propto t/\ln t$.

\begin{figure}[t]
    \centering
    \includegraphics[width=0.5\linewidth]{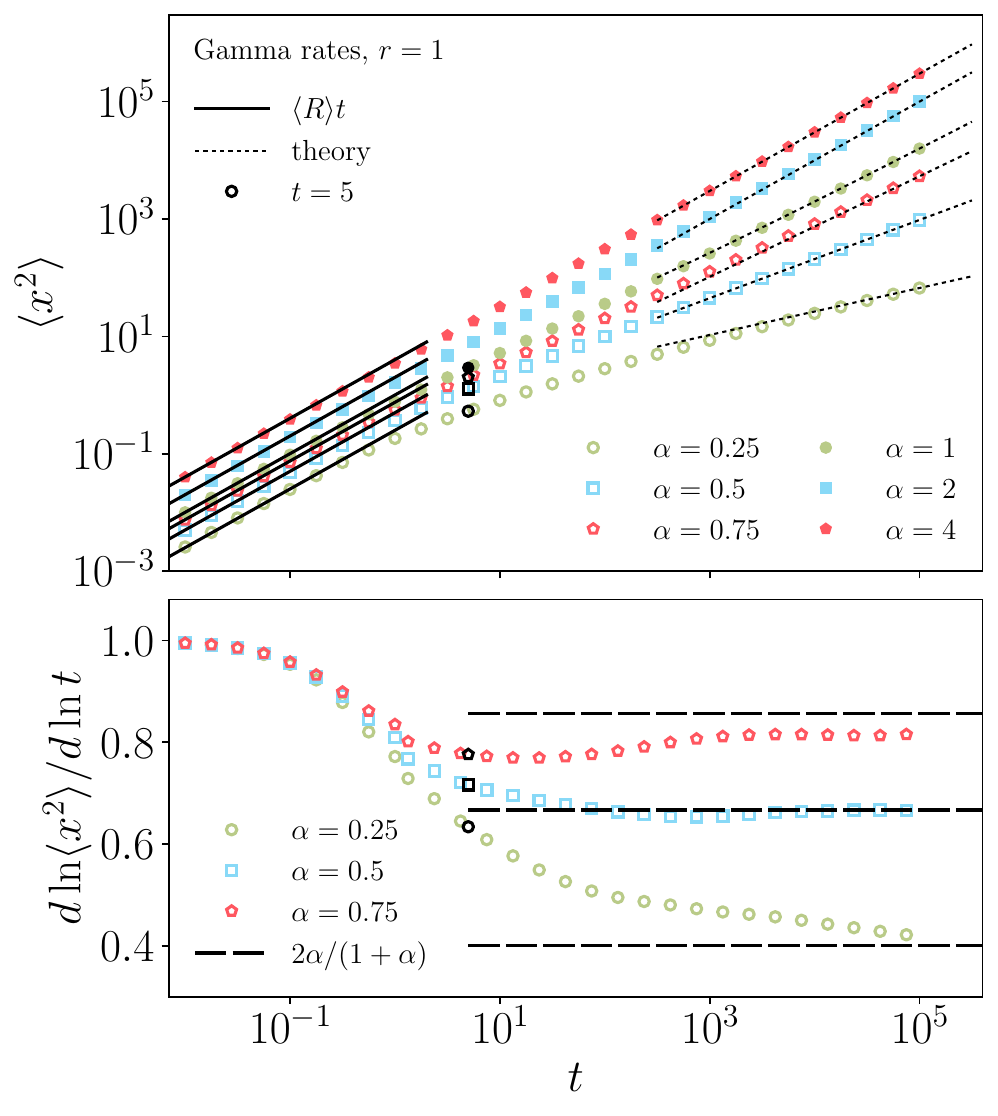}
    \caption{Mean-square displacement of the athermal model with Gamma-distributed rates, Eq.~(\ref{eq:gamma-rates}), with $r=1$ (top), and its local exponent $d\ln\langle x^2\rangle/d\ln t$ for $\alpha<1$ (bottom). Hollow symbols: $\alpha=1/4$, $1/2$, $3/4$; filled symbols: $\alpha=1$, $2$, $4$. Solid lines: the short-time law $\langle x^2\rangle=\langle R\rangle t=\alpha rt$, drawn for $t\le2$. The dashed lines, labeled ``theory'' in the legend, are the long-time laws: in the top panel $t^{2\alpha/(1+\alpha)}$ for $\alpha<1$ and $t/\ln t$ for $\alpha=1$, with the amplitude fixed by the last point, and the parameter-free $(\alpha-1)rt$ for $\alpha>1$; in the bottom panel the exponents $2\alpha/(1+\alpha)$. The black symbols mark $t=5$, the time of Fig.~\ref{fig:pxt-gamma}. Numerical details are given in Appendix~\ref{APP1}.}
    \label{fig:msd-gamma}
\end{figure}

In Fig.~\ref{fig:msd-gamma} we show the mean-square displacement of this model for $\alpha$ between $1/4$ and $4$, over seven decades in time, together with its logarithmic derivative, the local exponent. At short times every curve follows $\langle x^2\rangle=\langle R\rangle t=\alpha r t$: for the symmetric nearest-neighbor walk $\langle x^2\rangle$ equals the mean number of jumps, which is $\langle R\rangle t$ to first order in $t$. The curves then bend away from this law and, for $\alpha<1$, approach the exponent $\xi=2\alpha/(1+\alpha)$. For $\alpha=1/2$ the local exponent reaches $2/3$ at $t\simeq10^3$, whereas for $\alpha=1/4$ and $3/4$ the approach is slower and still incomplete at $t=10^5$, a transient decaying as a small power of $t$. For $\alpha>1$ the exponent returns to unity and the amplitude approaches $(\alpha-1)rt$, as shown by the dashed lines. The time $t=5$, at which the density is analyzed below, is marked by the black symbols: it lies inside the crossover, where the local exponent is already between $0.6$ and $0.8$ for $\alpha\le1$.

\begin{figure}[t]
    \centering
    \includegraphics[width=0.6\linewidth]{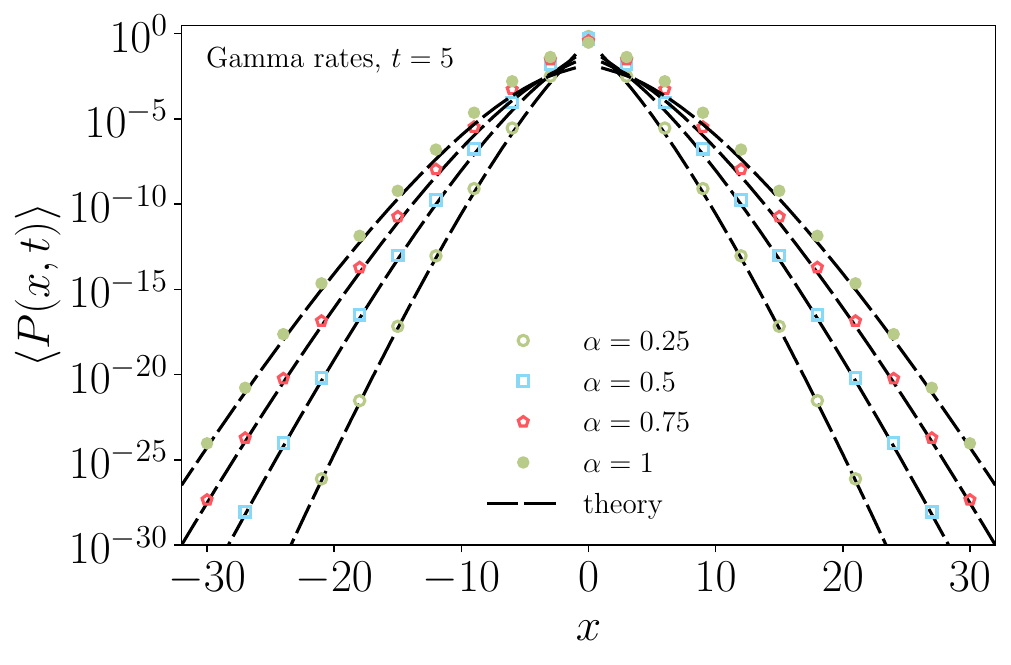}
    \caption{The disorder-averaged density $\langle P(x,t)\rangle$ at $t=5$ for the Gamma rates of Eq.~(\ref{eq:gamma-rates}) with $r=1$ and $\alpha=1/4$, $1/2$, $3/4$ and $1$ (symbols as in Fig.~\ref{fig:msd-gamma}), obtained by the importance-sampling method of Appendix~\ref{APP1}; the statistical errors are smaller than the symbols. The dashed lines are Eq.~(\ref{LBT}) with the moments of Eq.~(\ref{eq:gamma-rates}). The far tails follow the same law as the other models of Fig.~\ref{fig:pxt-models}, although all four cases are in the anomalous or marginal regime of Fig.~\ref{fig:msd-gamma}.}
    \label{fig:pxt-gamma}
\end{figure}

In Fig.~\ref{fig:pxt-gamma} we present $\langle P(x,t)\rangle$ at $t=5$ for $\alpha=1/4$, $1/2$, $3/4$ and $1$, compared with Eq.~(\ref{LBT}) evaluated with the moments of Eq.~(\ref{eq:gamma-rates}). The averaged density, shown down to $10^{-30}$ for $|x|\le30$, agrees with the theory for every $\alpha$. On the scale of the figure the two cannot be told apart.
Such small probabilities are out of reach of a direct average over realizations. As in Figs.~\ref{fig:px-asymp} and \ref{fig:pxt-models}, they were obtained by importance sampling of the disorder, described in Appendix~\ref{APP1}.

The conclusion of Fig.~\ref{fig:pxt-gamma} is that the Laplace-like regime, including the corrections of Eq.~(\ref{LBT}), is a property of the rate distribution alone and does not depend on the rates being of thermal origin. The two figures together also make explicit a point that underlies the whole paper. The long-time transport is controlled by the slow end of $f(R)$, through the convergence or divergence of $\langle 1/R\rangle$, whereas the large-$|x|$ tails at fixed $t$ are controlled by its fast end, through the moments $\langle R^q\rangle$. The same rate distribution can therefore produce anomalous diffusion and Laplace-like tails at once, and the tails are described by the same formula on both sides of $\alpha=1$, as they are on both sides of $T=T_g$ for the exponential model of Fig.~\ref{fig:pxt-models}. This is the quantitative content of the statement, made in the Introduction, that the Laplace-like regime is independent of whether the long-time dynamics is normal or anomalous.

\section{Fixed Disorder: Bypassing the Ensemble Average}\label{SecSingle}
\label{SecFix}

As noted in the Introduction, we now turn to another important case, namely a system with fixed disorder. Our aim is to analyze $P(x,t)$ for a given disorder realization, without averaging over the disorder, and to characterize its sample-to-sample fluctuations in the large-$x$ limit. In this setting, $P(x,t)$ is itself a random variable, whose value depends on the particular realization of the disorder. We focus on $x>0$; although a fixed disorder realization breaks left-right symmetry, the positive and negative directions are statistically equivalent. Using the direct-path approach, we derive the asymptotic form of $P(x,t)$ for large $x$.

\subsection{$P(x,t)$  for Fixed Disorder} 

 We start from the direct-path probability in Laplace space, Eq. (\ref{eq:direct-path-laplace-1})
\begin{equation}
\widehat{\mathrm{Prob}}(\rightarrow)
= \frac{1}{2^x}\left(\frac{1-\hat{\psi}_x(s)}{s}\right)\prod_{n=0}^{x-1}\hat{\psi}_n(s) 
\end{equation}
and $\hat{\psi}_n(s)$ was defined in Eq. 
(\ref{eq:waiting-time-dist-laplace}). 
As mentioned, the local waiting times on each site $n$  are exponentially distributed, their statistics determined by fixed random rates $R_n$, so that
\begin{equation}
\widehat{\mathrm{Prob}}(\rightarrow)
= \frac{1}{2^x}\left(\frac{1-\frac{R_x}{R_x+s}}{s}\right)\prod_{n=0}^{x-1}\frac{R_n}{R_n+s}
= \frac{1}{2^x R_x}\prod_{n=0}^{x}\frac{R_n}{R_n+s} .
\label{eqpole}
\end{equation}
The inverse Laplace transform is therefore
\begin{equation}
\mathrm{Prob}(\rightarrow)
= \int_{-i\infty}^{i\infty}\frac{ds}{2\pi i}\,
\frac{e^{st}}{2^x R_x}\prod_{n=0}^{x}\frac{R_n}{R_n+s} .
\label{eq:direct-no-approximations}
\end{equation}
For identical rates, $R_n=r$, this reduces to Eq.~(\ref{eqR07}). Eq.~(\ref{eq:direct-no-approximations}) can be evaluated exactly, yielding
\begin{equation}
\mathrm{Prob}(\rightarrow)
= \frac{1}{2^x R_x}\sum_{m=0}^{x} R_m e^{-R_m t}
\prod_{n=0,n\neq m}^{x}\frac{R_n}{R_n-R_m} ,
\label{eq:one-realization-direct-analytical}
\end{equation}
where we assume that all rates are distinct. In the long-time limit this expression is dominated by the smallest rate,
\begin{equation}
\mathrm{Prob}(\rightarrow)\propto e^{-R_{\min} t},
\qquad
R_{\min}=\min\{R_0,\dots,R_x\},
\end{equation}
provided the minimum is unique. This behavior differs from the ordered case, for which $\mathrm{Prob}(\rightarrow)\propto t^{|x|}e^{-rt}$. If the minimal rate is shared by two sites, the asymptotic behavior becomes $\mathrm{Prob}(\rightarrow)\propto t\,e^{-R_{\min} t}$, as follows from a straightforward pole analysis of Eq.~(\ref{eqpole}).

To analyze the large-$x$ limit, we return to Eq.\,(\ref{eq:direct-no-approximations}),
and rewrite all the $s$-dependent factors in exponential form
\begin{equation}
    \mathrm{Prob}(\rightarrow) = \int_{-i \infty}^{i \infty} \frac{ds}{2 \pi i} \frac{ \exp \left\{ s t + \sum_{n=0}^x \ln \left( \frac{R_n}{R_n + s} \right) \right\}}{2^x R_x} \,  .
\end{equation}
We can write the exponent as the auxiliary function
\begin{equation} g(s) = st + \sum_{n=0}^x \ln \left( \frac{R_n}{R_n + s} \right) \, . \label{eq:g(s)-direct-def-fixed-disorder}
\end{equation}
In order to employ the saddle-point method of solving integrals, we must have a large parameter, $x$, in the exponent. 
We find the saddle point $s^*$ using
\begin{equation}
g'(s^*) = t - \sum_{n=0}^x \frac{1}{R_n + s^*} =  0  
\end{equation} 
hence clearly $s*$ is large if $t$ is fixed and $x$ is large.  
We will soon find $s^*$, but for now we can write the terms in the sum as
\begin{equation} 
\frac{1}{R_n + s} = \frac{1}{s} \frac{1}{1 + \frac{R_n}{s}} \approx \frac{1}{s} \left\{ 1 - \frac{R_n}{s} + \frac{R_n^2}{s^2} + \dots \right\} \approx \frac{1}{s}  - \frac{R_n}{s^2} + \frac{R_n^2}{s^3} + \dots \, ,
\end{equation}
to find that
\begin{equation}
g'(s^*)  \approx t - \frac{x+1}{s^*} + \frac{\sum_{n=0}^x R_n}{{s^*}^2} - \frac{\sum_{n=0}^x R_n^2}{{s^*}^3}  \, .
\label{eqSSUUMM}
\end{equation}
Using $g'(s^*)=0$, the series expansion of the saddle point is
\begin{equation}
s^* \sim \frac{x}{t} + \frac{1}{t} - \frac{1}{x} \sum_{n=0}^x R_n \, ,
\label{eqsstar}
\end{equation}
where the leading contribution is $x/t$, while the remaining terms are small. In particular, the last term on the right-hand side of Eq.~(\ref{eqSSUUMM}) is negligible in the large-$x$ limit. The correction ${\sum_{n=0}^x R_n}/{x}$ in Eq.~(\ref{eqsstar}) approaches a constant, since by the law of large numbers $\lim_{x\to\infty} (\sum_{n=0}^x R_n)/x=\langle R\rangle$.
Plugging  $s^*$ into the inverse Laplace transform, and using the saddle point approximation
to leading order, as we did in  Eq. (\ref{eq:prob-theo-general-expression}), we find the asymptotic large-$x$ expression for $\mbox{Prob}(\rightarrow)$. Then using the direct-path approximation
for the occupation probability $P(x,t)$
we find 
\begin{equation}
    \mathrm{P}(x,t) \simeq \mathrm{Prob}(\rightarrow) \sim \frac{ \exp\left\{- \left( \frac{1}{x} \sum\limits_{m=0}^x R_m \right) t \right\} }{\sqrt{2 \pi x}} \left[ \prod_{n=0}^{x-1} \frac{e R_n t}{2x} \right]   \, . \label{eq:one-realization-direct-prob}
\end{equation}
We see that $P(x,t)$, for large but finite $x$, depends explicitly on the underlying disorder realization through a multiplicative dependence on the local rates $R_n$.
We verify the validity of the approach numerically, for fixed realizations of disorder and several models of the rates, thermal and athermal. Fig.\,\ref{fig:lln-models} shows that the leading large-$x$ decay of $\ln P(x,t)$ that follows from Eq.~(\ref{eq:one-realization-direct-prob}) is reached in every realization, a point we return to below, and Fig.\,\ref{fig:direct-path-single-realization} compares the full packets with Eq.~(\ref{eq:one-realization-direct-prob}). We show that $P(x,t)$ breaks left-right symmetry,
exhibits sample specific fluctuations, but still its shape is captured by the direct path method without any fitting. 
In Appendix \ref{APP2} we show how averaging Eq. (\ref{eq:one-realization-direct-prob}) yields Eq. (\ref{eq:leading-prob-direct}). 

\subsection{Law of Large Numbers for $P(x,t)$}

\begin{figure}
    \centering
    \includegraphics[width=0.5\linewidth]{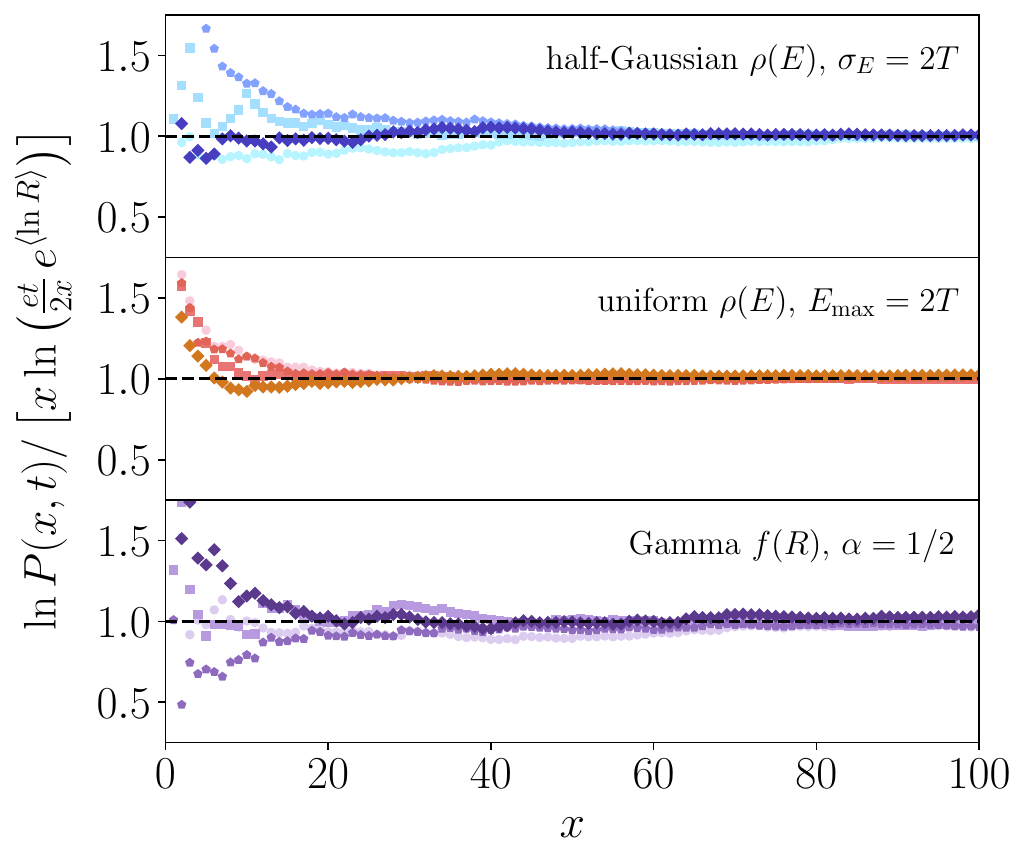}
    \caption{The law of large numbers for $\ln P(x,t)$, Eq.~(\ref{eqLLN}), at the level of a single realization of the disorder, without any averaging. The ratio of $\ln P(x,t)$ to its leading large-$x$ form $x\ln[e t\, e^{\langle\ln R\rangle}/2x]$, Eq.~(\ref{eqLLN-athermal}), is shown at $t=1$, out to $x=100$, for four independent realizations (symbols) of three models of the rates: a half-Gaussian density of states $\rho(E)$ with $\sigma_E=2T$ (top), a uniform $\rho(E)$ with $E_{\max}=2T$ (middle), both with $r=1$, and the athermal Gamma rates $f(R)$ of Eq.~(\ref{eq:gamma-rates}) with $\alpha=1/2$ and $r=1$ (bottom). Here $\langle\ln R\rangle=-\langle E\rangle/T$ for the thermal models, Eq.~(\ref{eq:LLN-energy}), and $\langle\ln R\rangle=\psi(\alpha)+\ln r$ for the Gamma rates. At large $x$ the ratio approaches unity in every realization and every model. The same realizations are used in Figs.~\ref{fig:direct-path-single-realization} and \ref{fig:clt-models}.}
    \label{fig:lln-models}
\end{figure}

\begin{figure*}
    \centering
    \includegraphics[width=0.95\linewidth]{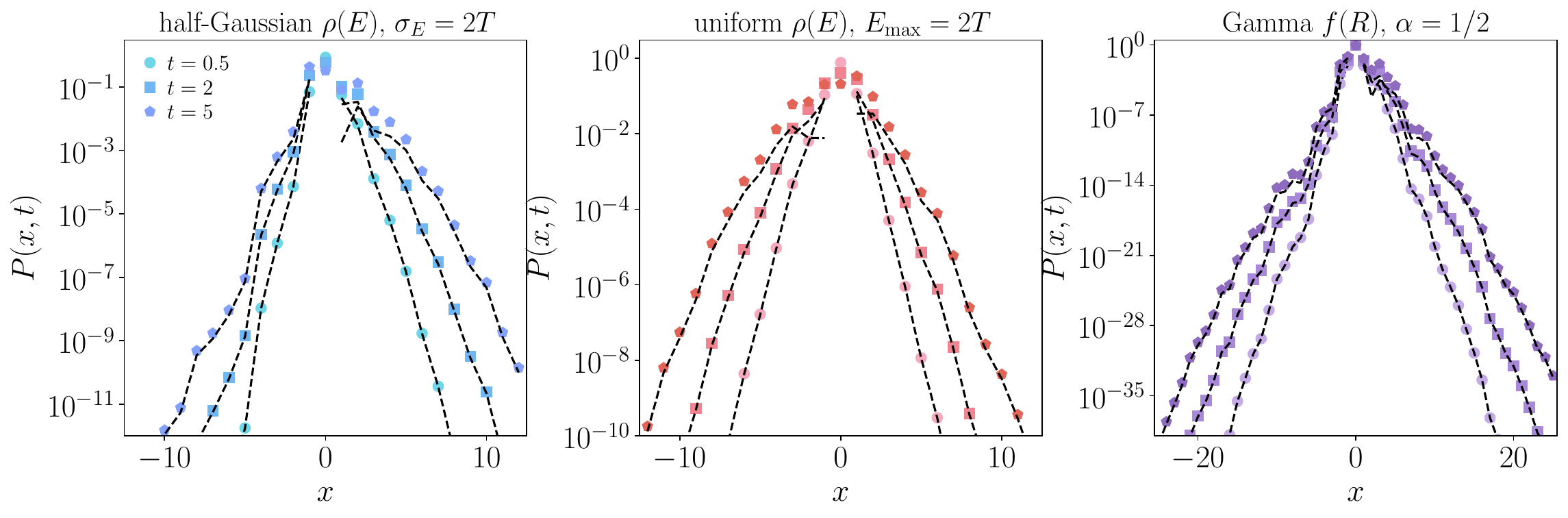}
    \caption{The probability $P(x,t)$ of occupying site $x$ at time $t$ in one fixed realization of the disorder, without any averaging, for the three models of Fig.~\ref{fig:lln-models}: the half-Gaussian $\rho(E)$ with $\sigma_E=2T$ (left), the uniform $\rho(E)$ with $E_{\max}=2T$ (middle) and the Gamma $f(R)$ with $\alpha=1/2$ (right), the first realization of Fig.~\ref{fig:lln-models} in each case. The symbols are the numerical solution of Eq.~(\ref{eq01}) at $t=0.5$, $2$ and $5$ (legend in the left panel; the panels are cut at $P=10^{-12}$, $10^{-10}$ and $10^{-39}$, respectively), and the dashed lines are the fixed-realization prediction, Eq.~(\ref{eq:one-realization-direct-prob}), evaluated with the rates of that realization and no fitting. The packets break the left-right symmetry and are not smooth, and these sample-specific features are reproduced by the direct-path formula.}
    \label{fig:direct-path-single-realization}
\end{figure*}

The probability of finding a particle at site $x$ at time $t$, $P(x,t)$, is a random variable, since the energies and hence the escape rates are random. Nevertheless, we expect the leading large-$x$ behavior of $\ln P(x,t)$ to become independent of the particular disorder realization. Our goal is to establish this property using the law of large numbers. As shown in Fig.~\ref{fig:direct-path-single-realization}, for large but finite $x$, $P(x,t)$ exhibits strong sample-dependent fluctuations. According to our theory, Eq.~(\ref{eq:one-realization-direct-prob}), the dependence on the rates $R_n$ is multiplicative, and it is therefore natural to consider $\ln P(x,t)$:
\begin{equation}
    \ln P(x,t)  \approx x \ln \left[ \frac{et}{2x} \right] + \sum_{n=0}^{x-1} \ln R_n - t \langle R \rangle - \frac{\ln (2 \pi x)}{2} \, .
\end{equation}
Here the sample mean $\frac{1}{x}\sum_{m=0}^{x}R_m$ in the exponent of Eq.~(\ref{eq:one-realization-direct-prob}) was replaced by its large-$x$ limit $\langle R\rangle$, using the law of large numbers.
Focusing on the thermal trap model, the escape rates obey the Arrhenius law $R_n = r e^{-E_n/T}$. Substituting this relation into the previous equation gives
\begin{align}
     \ln  P(x,t)  &\approx x \ln \left[ \frac{e r t}{2x} \right] - \sum_{n=0}^{x-1} \frac{E_n}{T} - t \left\langle R \right\rangle - \frac{\ln (2 \pi x)}{2}  \, ,
     \label{eq104}
\end{align}
To obtain the leading limiting behavior, we divide Eq.~(\ref{eq104}) by $x$. 
Using the law of large numbers, $\sum_{n=0}^{x-1} E_n/x \to \langle E \rangle$, while the remaining terms vanish as $x\to\infty$, and hence
\begin{equation}
\lim_{x\to\infty}
\left[
\frac{\ln P(x,t)}{x}
-
\ln\left(\frac{e r t}{2x}\right)
\right]
=
-\frac{\langle E\rangle}{T},
\label{eq:LLN-energy}
\end{equation}
where $\langle E \rangle = \int_0^\infty E \rho(E)\,{\rm d}E$.
This form makes explicit that the leading contribution from the disorder is governed by the mean energy $\langle E\rangle$. Equivalently, emphasizing the spatial decay of $P(x,t)$, we may write
\begin{equation} 
\frac{\ln\left[ P(x,t) \right]}{x}
\sim
\ln \left[
\frac{e r t \exp\left(-\langle E\rangle/T\right)}{2x}
\right].
\label{eqPPP}
\end{equation}
Rearranging this expression gives
\begin{equation}
\lim_{x \to \infty}
\frac{\ln \left[ P(x,t) \right]}
{x \ln \left[
\frac{e r t \exp\left(-\langle E\rangle/T\right)}{2x}
\right]}
=1.
\label{eqLLN}
\end{equation}
which is demonstrated in Fig.~\ref{fig:lln-models} using numerical simulations at very large but finite $x$ (notice that the $x$ scale there is much larger than that in Fig.~\ref{fig:direct-path-single-realization}). Eq.~(\ref{eqLLN}) shows that the leading large-$x$ behavior of $\ln P(x,t)$ is the same for almost every disorder realization, provided that $\langle E\rangle$ is finite. Thus, the exponential-like spatial decay found in the disorder-averaged problem persists at the level of a single disorder realization.
Furthermore, for the widely used exponential density of states $\rho(E)$,
one has $\langle E\rangle/T=T_g/T$ in Eq.~(\ref{eq:LLN-energy}).
The ratio $T/T_g$ also serves as the key control parameter in the long-time
dynamics of the trap model, where the glassy regime corresponds to $T<T_g$.
In contrast, the present large-$x$ result does not require this restriction
and remains valid on both sides of $T=T_g$.

For athermal rates, drawn directly from $f(R)$, there are no energies $E_n$ and no temperature, so that $\langle E\rangle$ and $T$ in Eqs.~(\ref{eq:LLN-energy})--(\ref{eqLLN}) are not defined. The law of large numbers is then applied to the sum of $\ln R_n$ in the equation preceding Eq.~(\ref{eq104}), $\lim_{x\to\infty}\sum_{n=0}^{x-1}\ln R_n/x=\langle\ln R\rangle$, and Eq.~(\ref{eqLLN}) is replaced by
\begin{equation}
\lim_{x \to \infty}
\frac{\ln \left[ P(x,t) \right]}
{x \ln \left[
\frac{e t \exp\left(\langle \ln R\rangle\right)}{2x}
\right]}
=1,
\label{eqLLN-athermal}
\end{equation}
where $\langle \ln R\rangle=\int_0^\infty \ln R\, f(R)\,{\rm d}R$ is assumed finite. For example, $\langle\ln R\rangle=\psi(\alpha)+\ln r$ for the Gamma rates of Table\,\ref{tab:energy_densities}, where $\psi$ is the digamma function. With the Arrhenius law, Eq.~(\ref{EqArr}), $\langle\ln R\rangle=\ln r-\langle E\rangle/T$ and Eq.~(\ref{eqLLN}) is recovered. Eq.~(\ref{eqLLN-athermal}) is tested in Fig.~\ref{fig:lln-models} as well.

We now turn to a more refined description of the sample-to-sample
fluctuations of $P(x,t)$ using the central limit theorem.

\subsection{Central Limit Theorem for $\ln P(x,t)$}

We now consider distributions $\rho(E)$ with finite mean and variance, so that the central limit theorem applies to the sum of the random energies in Eq.~(\ref{eq104}). In particular, let us define the shifted and scaled logarithm of the occupation probability,
\begin{equation}
S_x \equiv
\frac{\ln P(x,t)-\mu}{\sqrt{x} \sigma}
\simeq
\frac{\sum_{n=0}^{x-1}\left(\langle E\rangle-E_n\right)}
{\sqrt{x} T\sigma},
\label{eqSOB}
\end{equation}
with
\begin{align}
\mu &\equiv  x \ln \left[ \frac{e r t}{2x} \right] - \frac{x \langle E \rangle}{T} - \frac{\ln (2 \pi x)}{2} \label{eq:mean-normal-lnPxt}\\
    \sigma^2 & \equiv \frac{\left( \left\langle E^2 \right\rangle - \left\langle E \right\rangle^2 \right)}{T^2} \, , \label{eq:variance-normal-lnPxt}
\end{align}
Here, $\mu$ gives the deterministic large-$x$ contribution to $\ln P(x,t)$, while Eq.~(\ref{eqSOB}) reveals a direct relation between two levels of fluctuations: those of the spatial packet and those of the underlying random energy landscape. In this sense, the irregular spatial structure of the packet is not merely noise around its universal large-$x$ form; it carries an imprint of the quenched landscape through which the particle propagates. The fluctuations of $\ln P(x,t)$ therefore provide a statistical image of the fluctuations of the environment itself. Notice also that the term $\ln(2\pi x)/2$ in Eq.~(\ref{eq:mean-normal-lnPxt}) is subleading in the large-$x$ limit.

For athermal rates, drawn directly from $f(R)$, there are no energies $E_n$, and the same steps are applied to the equation preceding Eq.~(\ref{eq104}), where the disorder enters through $\sum_n\ln R_n$. Eqs.~(\ref{eqSOB})--(\ref{eq:variance-normal-lnPxt}) are then replaced by
\begin{align}
S_x &\simeq \frac{\sum_{n=0}^{x-1}\left(\ln R_n-\langle \ln R\rangle\right)}{\sqrt{x}\,\sigma}, \label{eqSOB-athermal}\\
\mu &\equiv x \ln \left[ \frac{e t}{2x} \right] + x \langle \ln R \rangle - \frac{\ln (2 \pi x)}{2}, \label{eq:mean-normal-lnPxt-athermal}\\
\sigma^2 &\equiv \left\langle (\ln R)^2 \right\rangle - \left\langle \ln R \right\rangle^2 , \label{eq:variance-normal-lnPxt-athermal}
\end{align}
where $\langle \ln R\rangle=\int_0^\infty \ln R\, f(R)\,{\rm d}R$, and the mean and variance of $\ln R$ are assumed finite. With the Arrhenius law, Eq.~(\ref{EqArr}), these expressions reduce to the thermal ones, Eqs.~(\ref{eqSOB})--(\ref{eq:variance-normal-lnPxt}).

\begin{figure}
    \centering
    \includegraphics[width=0.9\linewidth]{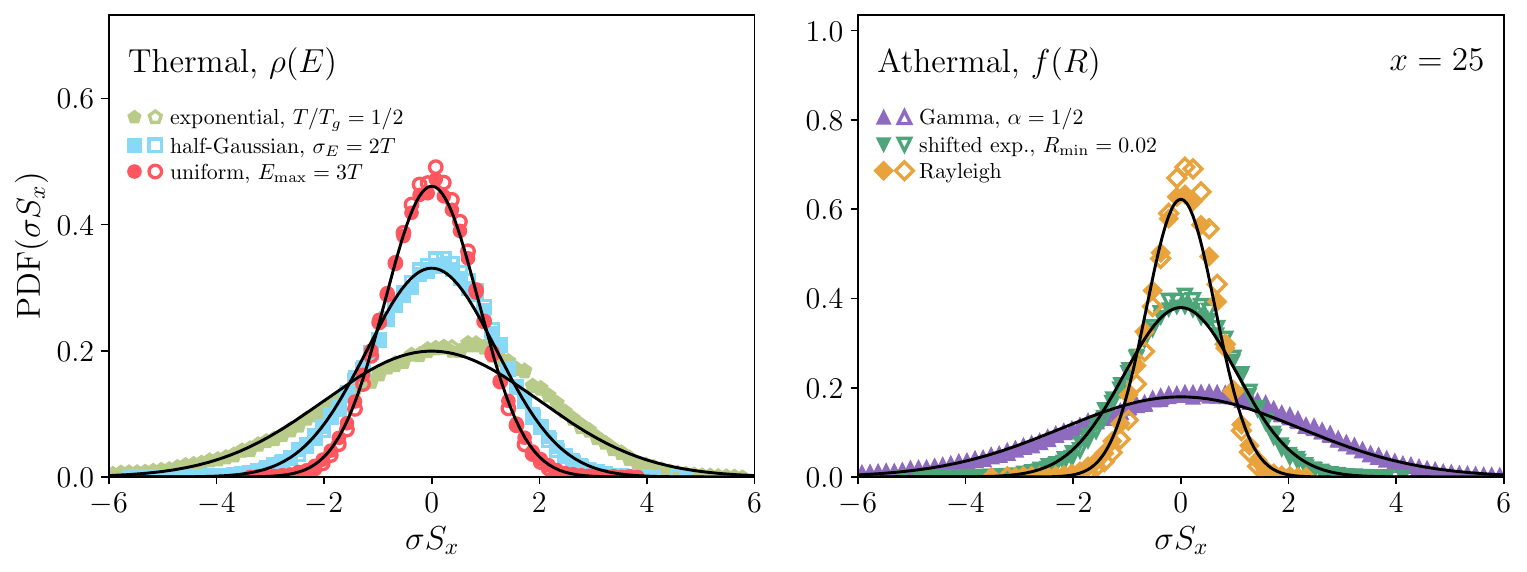}
    \caption{Sample-to-sample statistics of $\ln P(x,t)$ at the fixed site $x=25$, over $10^5$ independent realizations, at $t=1$ (filled symbols) and $t=5$ (hollow symbols), for three thermal (left) and three athermal (right) types of disorder, listed in the legends and detailed in Table\,\ref{tab:energy_densities}. Plotted is the distribution of $\sigma S_x=(\ln P-\mu)/\sqrt{x}$, with $S_x$ defined in Eq.~(\ref{eqSOB}). The black lines are the Gaussians predicted by Eq.~(\ref{eqLog}), of zero mean and variance $\sigma^2$, with no fitting parameter. The distribution of $\ln P(x,t)$ is close to Gaussian already at $x=25$, for thermal and athermal rates alike, with a width set by the fluctuations of the rates. The small deviations that remain at this $x$ are quantified in Appendix \ref{APP1}.}
    \label{fig:clt-models}
\end{figure}

By the central limit theorem,
\begin{equation}
S_x \xrightarrow{d} \mathcal{N}(0,1),
\label{eqLog}
\end{equation}
meaning that $S_x$ converges in distribution to a Gaussian random variable with zero mean and unit variance. Consequently, for large $x$, $\ln P(x,t)$ is asymptotically normally distributed, as demonstrated in Fig.~\ref{fig:clt-models} for thermal and athermal models of the rates, and hence $P(x,t)$ is asymptotically log-normally distributed. Remarkably, the width of these fluctuations is determined directly by the fluctuations of the underlying energy landscape through Eq.~(\ref{eq:variance-normal-lnPxt}). Thus, while the law of large numbers determines the universal large-$x$ spatial decay, the fluctuations around this limiting form retain quantitative information about the quenched environment.

The key difference between the law of large numbers in Eq.~(\ref{eq:LLN-energy}) and the central-limit result in Eq.~(\ref{eqLog}) lies in the scaling with $x$. In the former, $\ln P(x,t)$ is scaled by $x$, so that the sample-to-sample fluctuations, which are of order $\sqrt{x}$, vanish in the large-$x$ limit. In the latter, scaling by $\sqrt{x}$ retains these fluctuations and reveals their Gaussian form.

We can now answer the question raised in the Introduction. The quantity $\ln P(x,t)/x$ is self-averaging at large $x$, as shown by Eq.~(\ref{eq:LLN-energy}). The probability $P(x,t)$ itself is not. By Eq.~(\ref{eq:one-realization-direct-prob}) a typical realization decays as $[e t\,e^{\langle\ln R\rangle}/2x]^{x}$, while by Eq.~(\ref{eq08}) the average decays as $[e t\langle R\rangle/2x]^{x}$. Since $\langle R\rangle>e^{\langle\ln R\rangle}$ for any disorder, the ratio of $\langle P(x,t)\rangle$ to a typical $P(x,t)$ grows as $\exp[x(\ln\langle R\rangle-\langle\ln R\rangle)]$. The average is therefore dominated by rare realizations in which the rates between $0$ and $x$ are larger than usual, and a finite set of realizations underestimates it in the far tail. For the same reason the average cannot be obtained from the log-normal law of Eq.~(\ref{eqLog}), which describes the typical fluctuations only.

\section{The annealed CTRW approximation}
\label{SecCTRW}

The CTRW model corresponds to an annealed, mean-field version of the trap model \cite{Bouchaud1990}. In this description, spatial heterogeneity is removed, and the quenched disordered environment is replaced by a random walk on the lattice with an $x$-independent waiting-time distribution, $\psi_x(\tau)\to \langle\psi(\tau)\rangle$, given in Eq.~(\ref{eqann}). Consequently, CTRW theory does not capture the sample-to-sample fluctuations of $P(x,t)$, although it may provide an approximation for the disorder-averaged propagator $\langle P(x,t)\rangle$. The key question is whether this annealed approximation remains valid in the regime where the Laplace-like spatial law emerges.

For a direct path, as discussed above, the particle never revisits a previously encountered site. The direct-path contribution obtained from the standard CTRW is therefore identical to that of the quenched trap model. The distinction between the two models appears only when indirect paths are included, since these trajectories revisit previously sampled sites. In the quenched model, repeated visits probe the same local escape rates and thereby generate correlations between the trajectory and the disorder, whereas in the CTRW each waiting time is sampled anew from $\langle\psi(\tau)\rangle$.

Our goal here is to characterize these differences in the large-$|x|$ regime at finite times, a regime distinct from the standard long-time limit \cite{Burov2017}. In the well-known case of an exponential density of states, with $\alpha=T/T_g<1$, the ensemble-averaged mean-square displacement of the CTRW scales as $\langle x^2(t)\rangle\propto t^\alpha$, whereas the quenched trap model in one dimension gives $\langle x^2(t)\rangle\propto t^{2\alpha/(1+\alpha)}$, demonstrating that the two descriptions differ strongly in the disorder-dominated regime \cite{Bouchaud1990,Monthus2003,Burov2011}. Here we focus instead on the finite-time far tails. Nevertheless, we expect, and indeed find, that the deviations between the two models become more pronounced as the disorder strength increases. This behavior is controlled by fluctuations of the local transition rates and therefore disappears in the ordered limit.

As noted above, the waiting-time distribution at every site in the CTRW is replaced by the same ensemble-averaged distribution. Consequently, it does not matter at which position along the path the particle jumps back and forth. The distinction between the different zig-zag paths introduced in Eqs.~(\ref{eq:zig-middle}-\ref{eq:zig-end}) is therefore irrelevant for the CTRW analysis, considerably simplifying the calculation. Exploiting this spatial homogeneity, we use the same symbol $\looparrowright$ to represent all possible single-backtracking paths, since all trajectories with $n=|x|+2$ steps contribute with the same probability.

Using $\langle \hat{\psi}(s) \rangle$ Eq.  (\ref{eq:avg-psi-s})
we can calculate directly the probability of a trajectory with a single backtracking excursion from the Laplace transform
\begin{equation}
    \widehat{\mathrm{Prob}}_{\mathrm{CTRW}}(\looparrowright)
    =
    \frac{1}{2^{|x|+2}}
    \langle \hat{\psi}(s) \rangle^{|x|+2}
    \left(
    \frac{1-\langle \hat{\psi}(s)\rangle}{s}
    \right) \, ,
\end{equation}
by evaluating the integral
\begin{equation}
    \mathrm{Prob}_{\mathrm{CTRW}}(\looparrowright)
    =
    \frac{1}{2^{|x|+2}}
    \int_{0^+-i\infty}^{0^++i\infty}
    \frac{ds}{2\pi i} e^{g_\looparrowright(s)} \, ,
    \label{eq:ctrw-integral}
\end{equation}
with the auxiliary function defined as
\begin{equation}
    g_\looparrowright(s)
    =
    st+(|x|+2)\ln\langle\hat{\psi}(s)\rangle
    +\ln\left[1-\langle\hat{\psi}(s)\rangle\right]
    -\ln s \, .
\end{equation}
We now use the saddle-point method, as in the previous section. First, we find the saddle point $s^*$, where $g'_\looparrowright(s^*)=0$,
\begin{equation}
    s^*
    \sim
    \frac{|x|}{t}
    +
    \left(
    \frac{3}{t}
    -
    \frac{\langle R^2\rangle}{\langle R\rangle}
    \right) \, .
\end{equation}
We do not need to go beyond the leading order. Using the saddle-point method, the integral in Eq.~(\ref{eq:ctrw-integral}) can therefore be evaluated asymptotically, yielding
\begin{equation}
    \mathrm{Prob}_\mathrm{CTRW}(\looparrowright)
    \approx
    \frac{e^{- \frac{\Rb}{\Ra}t}}{\sqrt{2\pi |x|}}
    \left[
    \frac{e\Ra t}{2|x|}
    \right]^{|x|}
    \left[
    \frac{t^2\Ra^2}{4|x|^2}
    \right] \, .
\end{equation}
Our complete approximation for the propagator of the CTRW model is then
\begin{align}
    P_\mathrm{CTRW}(x,t)
    &\approx
    \mathrm{Prob}_\mathrm{CTRW}(\rightarrow)
    +( |x|+2 )\mathrm{Prob}_\mathrm{CTRW}(\looparrowright)
    \nonumber\\
    &\approx
    \frac{e^{- \frac{\Rb}{\Ra}t}}{\sqrt{2\pi |x|}}
    \left[
    \frac{e\Ra t}{2|x|}
    \right]^{|x|}
    \left\{
    1-\frac{1}{12|x|}
    +\frac{t}{|x|}
    \left[
    \frac{\Rb-\Ra^2}{\Ra}
    \right]
    +\frac{t^2}{|x|}
    \left[
    \frac{\Rc}{\Ra}
    -\frac{\Rb^2}{\Ra^2}
    +\frac{\Ra^2}{4}
    \right]
    \right\} \, .
    \label{eqRW}
\end{align}
In particular, the leading term of Eq.~(\ref{eqRW}) gives for the CTRW the same limiting law as for the quenched model, Eq.~(\ref{eq:asymp-general}),
\begin{equation}
\lim_{|x| \to \infty }
\frac{-\ln P_\mathrm{CTRW}(x,t)}
{|x| \ln\left( \dfrac{2|x|}
{e\langle R\rangle t} \right)}
=1 ,
\label{eq:asymp-ctrw}
\end{equation}
so that the annealed and quenched descriptions share the exponential-like decay and its dependence on the single parameter $\langle R\rangle$; they differ in the corrections of order $1/|x|$. This is illustrated in Fig.~\ref{fig:px-asymp} for the CTRW built from the Rayleigh rates of Table\,\ref{tab:energy_densities}: its propagator, obtained from the Montroll-Weiss formula~\cite{Montroll1965,Metzler2000}, approaches the limit as the quenched models do and is described by Eq.~(\ref{eqRW}).
The $t^2/|x|$ term differs from the corresponding result for the quenched model, Eq.~(\ref{LBT}), since the latter captures correlations between the path and the environment, as explained above. We can compare the CTRW result, Eq.~(\ref{eqRW}), with the propagator of the quenched trap model through
\begin{equation}
    \frac{\langle P(x,t)\rangle-P_\mathrm{CTRW}(x,t)}
    {\langle P(x,t)\rangle}
    \sim
    \frac{t^2}{|x|}
    \left[
    \frac{\langle R^2\rangle^2-\langle R\rangle^4}
    {4\langle R\rangle^2}
    \right] \, ,
    \label{eqctrwvsq}
\end{equation}
where $\langle P(x,t)\rangle$ is the disorder-averaged propagator of the quenched trap model given in Eq.~(\ref{LBT}).

The deviation between the two models therefore grows with fluctuations of the transition rates and hence with the strength of disorder. In the limit $|x|\to\infty$, only the direct path survives at leading order, and the distinction between the annealed and quenched descriptions disappears. At any finite $|x|$, however, the two models yield different results even after disorder averaging. The exception, as expected, is the ordered case, for which the variance of $R$ vanishes. The deviation in Eq.~(\ref{eqctrwvsq}) decays slowly as $1/|x|$, implying that the annealed CTRW approximation becomes asymptotically exact only gradually, and quenched-disorder effects can remain appreciable at large but finite distances. This deviation increases with time, since at very short times the contribution of indirect paths is strongly suppressed.

While the leading term in Eq.~(\ref{eqRW}) is known from previous works \cite{Wang2020,Barkai2020}, the correction terms derived here are new and, to the best of our knowledge, have not been reported previously in the CTRW literature. This difference stems from our approach, which is based on a direct treatment of the contributions from direct paths and paths containing a single backtracking event. Moreover, rather than considering the conventional large-deviation limit in which both $x$ and $t$ become large with $x/t$ held fixed, we study the asymptotic regime in which $|x|$ is large while $t$ remains fixed.

\twocolumngrid

\section{Summary}

Our theoretical analysis, based on a master equation for hopping in a disordered system, demonstrates the emergence of exponential-like tails in the disorder-averaged propagator $\langle P(x,t)\rangle$, as observed in a broad range of physical systems. Remarkably, for thermal models, the form of this decay is the same for any density of trap states and any temperature, which enter the leading behavior only through the mean rate $\langle R\rangle$, revealing a universality that extends beyond specific models.
 In particular, we show that, at large $|x|$, $\langle P(x,t)\rangle$ exhibits a universal exponential-like decay with a logarithmically varying spatial decay rate, independently of the microscopic details of the disorder. The analysis assumes that the transition rates are independent and identically distributed random variables and requires only the mild condition that their moments $\langle R^q\rangle$ remain finite. Eq.~(\ref{LBT}) shows how low-order moments of the transition rates control the finite-$|x|$ corrections to the universal large-distance behavior. This clearly differs from the long-time limit, where the moments of the waiting times between jumps control the shape of the packet near its center. We also tested the theory on an athermal model with Gamma-distributed rates, Sec.~\ref{SecGamma}, which confirms that the main results do not depend on the thermal origin of the rates and illustrates this separation: a single parameter drives the long-time dynamics from normal to anomalous diffusion, while the large-$|x|$ tails remain described by Eq.~(\ref{LBT}) on both sides of the transition.

To obtain these results, we first analyze direct paths, which provide a limiting law for $\langle P(x,t)\rangle$, Eq.~(\ref{eq:asymp-general}). For moderately large $|x|$, however, the dynamics is no longer dominated solely by such paths, and contributions from trajectories that meander and backtrack become significant. We therefore extend the analysis to include paths with a single backtracking event. This leads to an improved asymptotic expression for $\langle P(x,t)\rangle$, Eq.~(\ref{LBT}), which contains corrections decaying as $1/|x|$. The slow, non-exponential decay of these corrections implies that they remain significant even at relatively large distances and are essential for quantitative agreement with simulations. Importantly, while direct paths probe new sites at each step and are effectively uncorrelated, backtracking paths encode correlations between the particle trajectory and the quenched disorder, capturing the interplay between dynamics and environment. More broadly, the direct-path principle and its systematic corrections from backtracking trajectories provide a framework that may be extended to other disordered systems, including random-force and random-barrier models, biased trap models, and higher-dimensional transport.

We also analyze the propagator $P(x,t)$ for individual realizations of the disorder. We show in Eq.~(\ref{eqLog}) that the sample-to-sample fluctuations of $\ln[P(x,t)]$ are described by a normal distribution, revealing an additional form of universality that is insensitive to the specific disorder distribution. Remarkably, for thermal models, these fluctuations are governed by only two characteristics of the energy landscape: the mean trap depth and the variance of the trap energies. Our results therefore establish a direct relation between fluctuations of the spreading packet and fluctuations of the underlying energy landscape. Similar conclusions are obtained for athermal models, where $\ln R_x$ replaces the energy $E_x$. The typical packet and the averaged packet decay with different rate parameters, $e^{\langle\ln R\rangle}$ and $\langle R\rangle$ respectively. Hence $\ln P(x,t)/x$ is self-averaging while $P(x,t)$ is not, and the far tail of the average is carried by rare realizations.

Such sample-to-sample fluctuations are absent from CTRW theory, which provides an effectively annealed, mean-field description of the disorder. Moreover, even after disorder averaging, significant deviations from the CTRW prediction persist. As shown in Eq.~(\ref{eqctrwvsq}), the relative difference between the two theories decays only slowly with distance, as $1/|x|$, while within this asymptotic regime its magnitude grows as $t^2$. For this comparison, the CTRW is constructed using the disorder-averaged waiting-time probability density and its Laplace transform, $\langle\hat{\psi}(s)\rangle$. This annealed description neglects the correlations between the quenched disorder and the spreading probability packet that play a central role in the present work.

Our results provide a unified framework for understanding the emergence of Laplace-like statistics in quenched disordered systems. There is an important distinction, however, between this large $|x|$  behavior and the familiar long-time limiting laws governing the center of a spreading packet. As time increases, the central part of the packet approaches its limiting form, while the large-$|x|$ regime studied here is continuously pushed outward. Thus, Laplace-like transport does not reveal itself simply by waiting longer; rather, its asymptotic structure becomes accessible by extending the spatial domain of observation. This separation between long-time and large-distance limits may help explain why, despite the long history of diffusion theory, the origin and domain of validity of Laplace-like laws in physical systems have remained elusive.

$$ $$ 
\noindent {\bf Acknowledgements:} The support of Israel Science Foundation's grant 2311/25 is acknowledged.

\appendix
\section{Figure details}
\label{APP1}

The numerical results are obtained by solving the system of differential equations in Eq.\,(\ref{eq01}), with reflecting boundary conditions, using a Runge-Kutta scheme. The values of $R_x$ are chosen at the start and remain fixed for the duration of the run, generating the random rates in accordance with Table \ref{tab:energy_densities}. The disorder average $\langle P(x,t)\rangle$ shown in Figs.~\ref{fig:px-asymp}, \ref{fig:pxt-models} and \ref{fig:pxt-gamma} is obtained by importance sampling of the disorder, described below for Fig.~\ref{fig:pxt-models}. A direct average over independent realizations is used only where stated. 
Here we choose the size of the system to be large enough so that the boundary conditions do not affect the results.

\begin{itemize}
    \item[Fig.\,\ref{fig:px-asymp}:] For the exponential disorder, we used $T = T_g/2$, which leads to $\langle R \rangle = 1/(1+T_g/T)=1/3$. Notice that $T<T_g$, hence, this choice corresponds to the anomalous diffusion phase.  For the Gamma rates, we used $\alpha=1/2$ and $r=1$, hence $\langle R \rangle = 1/2$. The CTRW uses the Rayleigh rates with $r=1$, for which $\langle R \rangle=\sqrt{\pi}/2\approx 0.886$ and the mean waiting time $\langle 1/R\rangle=\sqrt{\pi}$ is finite. The averages of the two quenched models were obtained by the importance-sampling method described below for Fig.\,\ref{fig:pxt-models}, for $|x|\le 74$ (exponential) and $|x|\le 75$ (Gamma).

    \item[Fig.\, \ref{fig:direct_2}:] We use the exponential model with $T= 2 T_g$. Recall that all along $r=1$.
    
    \item[Fig.\,\ref{fig:pxt-models}:] Four models with $T=r=1$, with the moments $(\langle R\rangle,\langle R^2\rangle,\langle R^3\rangle)$ given in parentheses. Thermal rates: exponential density of states with $T/T_g=1/2$, $(1/3,\,1/5,\,1/7)$; half-Gaussian density of states with $\sigma_E=2T$, $(0.336,\,0.189,\,0.130)$. Athermal rates (lower block of Table\,\ref{tab:energy_densities}): Rayleigh rates $f(R)=2R\,e^{-R^2}$, $(\sqrt{\pi}/2,\,1,\,3\sqrt{\pi}/4)\approx(0.886,\,1,\,1.329)$; shifted exponential rates with $R_{\min}=0.2$ and $\mu=0.5$, $(0.7,\,0.74,\,1.118)$. For the athermal models the data were computed for $0\le x\le 20$ and mirrored to $x<0$. For these models a direct average over $10^5$ realizations is reliable only out to $|x|\simeq 8$--$15$ in the strongly disordered cases, since $\langle P(x,t)\rangle$ at large $|x|$ is carried by rare configurations. The averages shown were therefore obtained by importance sampling of the disorder: for each $(x,t)$, a Markov chain over rate configurations $\{R_y\}$ weighted by $P(x,t|\{R_y\})^{\lambda}\prod_y f(R_y)$ is run for a set of values $0\le\lambda\le1$, and $\ln\langle P(x,t)\rangle=\int_0^1\langle \ln P(x,t|\{R_y\})\rangle_\lambda\,{\rm d}\lambda$ is evaluated by quadrature in $\lambda$ (thermodynamic integration). The chains for $x>0$ and $x<0$ are independent and the statistical errors are smaller than the symbols. Where both are available, the importance-sampling and direct averages agree within $10\%$.

    \item[Fig. \ref{fig:CONT}:] Generated with the same parameters as in Fig. \ref{fig:direct_2}.

    \item[]\hspace*{-\leftmargin}Figs.\,\ref{fig:lln-models}--\ref{fig:clt-models}: Three models with $T=r=1$: half-Gaussian density of states with $\sigma_E=2T$, $(\langle\ln R\rangle,{\rm Var}\ln R,\langle R\rangle)=(-1.596,\,1.454,\,0.336)$; uniform density of states with $E_{\max}=2T$, $(-1,\,1/3,\,0.432)$; Gamma rates with $\alpha=1/2$, $(\psi(1/2),\psi_1(1/2),1/2)=(-1.964,\,4.935,\,1/2)$. For Figs.~\ref{fig:lln-models} and \ref{fig:direct-path-single-realization}, Eq.~(\ref{eq01}) was integrated on the sites $|x|<500$ with a fourth-order Runge-Kutta scheme (step $5\times10^{-4}$) for $P(x,t)e^{\kappa|x|}$ with $\kappa=3$, an exact rescaling of the linear system that keeps the deep tails above the underflow threshold; Fig.~\ref{fig:direct-path-single-realization} uses the first of the four realizations of Fig.~\ref{fig:lln-models}. For Fig.~\ref{fig:clt-models}, $10^5$ realizations on the sites $|x|\le200$ were integrated to $t=5$ with step $10^{-2}$; the models of that figure which are not listed above are the exponential density of states with $T/T_g=1/2$, $(\langle\ln R\rangle,{\rm Var}\ln R,\langle R\rangle)=(-2,\,4,\,1/3)$, the uniform density of states with $E_{\max}=3T$, $(-3/2,\,3/4,\,0.317)$, Rayleigh rates, $(-\gamma_E/2,\,\pi^2/24,\,\sqrt{\pi}/2)\approx(-0.289,\,0.411,\,0.886)$ with $\gamma_E$ Euler's constant, and shifted exponential rates with $R_{\min}=0.02$ and $\mu=0.5$, $(-1.121,\,1.104,\,0.52)$. The second entry of each triplet is the variance $\sigma^2$ of the Gaussians drawn in Fig.~\ref{fig:clt-models}. In that figure $\mu$ includes the subleading term $-t\langle R\rangle$ of Eq.~(\ref{eq104}). Two finite-$x$ effects remain visible at $x=25$: a residual asymmetry for the exponential density of states and for the Gamma rates, for which the distribution of $\ln R$ is strongly skewed, and, at $t=5$, a measured variance below its large-$x$ value, by $5\%$ for the widest distribution and $22\%$ for the narrowest one; the latter difference decreases as $x$ grows. This reduction is expected from Eq.~(\ref{eq:one-realization-direct-prob}). The term $-(t/x)\sum_m R_m$ in its exponent is correlated with $\sum_n\ln R_n$, which gives ${\rm Var}[\ln P(x,t)]\simeq x\sigma^2-2t\,{\rm Cov}(R,\ln R)+t^2\,{\rm Var}(R)/x$. At $t=5$ and $x=25$ this predicts a reduction between $4\%$ (exponential density of states) and $24\%$ (Rayleigh rates), close to the measured values.

    \item[Fig.\,\ref{fig:msd-gamma}:] Gamma rates, Eq.~(\ref{eq:gamma-rates}), with $r=1$ and $\alpha=1/4$, $1/2$, $3/4$, $1$, $2$, $4$. Eq.~(\ref{eq01}) was integrated by the Runge-Kutta scheme with step $0.02$ up to $t=10$ and by the Crank-Nicolson scheme with step $1$ beyond, which is accurate for the mean-square displacement at these late times, on lattices of $301$ to $4801$ sites with $400$ to $2000$ realizations of the disorder; the points at $t\le1$ come from a separate set of $2\times10^4$ realizations with step $10^{-3}$. The local exponent is the centered difference of $\ln\langle x^2\rangle$ on the logarithmic time grid.

    \item[Fig.\,\ref{fig:pxt-gamma}:] Same rates with $\alpha\le1$, $t=5$, every third site. The sampled probabilities are as small as $10^{-40}$ (the figure shows them down to $10^{-30}$), out of reach of direct averaging; $\langle P(x,t)\rangle$ was obtained instead by importance sampling of the disorder \cite{Hartmann2002}, using a Markov-chain Monte Carlo over the rate configurations $\{R_y\}$ with target density $\propto\prod_y f(R_y)\,P(x,t|\{R_y\})^{\lambda}$ and the thermodynamic-integration identity $\ln\langle P(x,t)\rangle=\int_0^1\langle\ln P(x,t)\rangle_\lambda\,d\lambda$ \cite{FrenkelSmit2002,GelmanMeng1998,Lartillot2006,FrielPettitt2008}, where $\langle\cdot\rangle_\lambda$ is the average over that density and $P(x,t|\{R_y\})$ is obtained by integrating Eq.~(\ref{eq01}) as above. The statistical errors of $\ln\langle P(x,t)\rangle$ are below $0.1$, and the results agree with direct averages wherever the latter are converged.

\end{itemize}

In all cases, the lattice spacing is set to unity and the rate scale to $r=1$. For the thermal models the temperature is $T=1$ and $R_x = r e^{- E_x/ T}$. These parameters are entered in the local rates.

\section{Recovering the ensemble average}
\label{APP2} 

We can recover the leading order, Eq.\,(\ref{eq:leading-prob-direct}), by averaging Eq.\,(\ref{eq:one-realization-direct-prob}) over the disorder. The disorder-dependent terms are
\begin{widetext}
\begin{equation}
    \left\langle \prod_{n=0}^{x-1} R_n e^{- \frac{1}{x} \left( \sum\limits_{m=0}^x R_m \right) t }  \right\rangle =  \sum_{\ell = 0}^\infty \frac{(-1)^\ell}{\ell!} \frac{t^\ell}{x^\ell} \left\langle \prod_{n=0}^{x-1} R_n \left( \sum\limits_{m=0}^x R_m \right)^\ell  \right\rangle \, .
\end{equation}
The power $\ell$ of the summation,  $\left( \sum\limits_{m=0}^x R_m \right)^\ell$ will contain all possible combinations of $\ell$. The leading contribution arises from terms in which all indices are distinct, that is,
\begin{equation}
    \left( \sum\limits_{m=0}^x R_m \right)^\ell \approx \frac{x!}{(x - \ell)!} \prod_{n=1, m_{n} \neq m_{n'}}^\ell R_{m_n} \approx x^\ell \prod_{n=1, m_{n} \neq m_{n'}}^\ell R_{m_n} \, ,
\end{equation}
and, therefore, the disorder average is
\begin{equation}
    \left\langle \prod_{n=0}^{x-1} R_n \left( \sum\limits_{m=0}^x R_m \right)^\ell \right\rangle \approx x^\ell \langle R^2 \rangle^{\ell} \langle R \rangle^{x-\ell} \, ,
\end{equation}
which we can plug into Eq.\,(\ref{eq:one-realization-direct-prob}) to obtain
\begin{align}
    \langle \mathrm{Prob}(\rightarrow) \rangle &\approx \frac{ 1 }{\sqrt{2 \pi x}}  \left[ \frac{e \langle R \rangle t}{2x} \right]^x \sum_{\ell=0}^\infty \frac{(-1)^\ell}{\ell!} \frac{t^\ell}{x^\ell} \frac{1}{\langle R \rangle^x}  x^\ell \langle R^2 \rangle^{\ell} \langle R \rangle^{x-\ell} \nonumber \\
    &\approx \frac{ 1 }{\sqrt{2 \pi x}}  \left[ \frac{e \langle R \rangle t}{2x} \right]^x \sum_{\ell=0}^\infty \frac{1}{\ell!} \left( - \frac{\langle R^2 \rangle t }{\langle R \rangle } \right)^\ell \nonumber \\
    &\approx \frac{ e^{-\frac{\langle R^2 \rangle t}{\langle R \rangle }} }{\sqrt{2 \pi x}}  \left[ \frac{e \langle R \rangle t}{2x} \right]^x \, ,
\end{align}
\end{widetext}
which is equivalent to Eq.\,(\ref{eq:leading-prob-direct}).

\bibliography{bib}

\end{document}